%% file: iclr2027_conference.tex
\documentclass{article} 
\usepackage{iclr2027_conference,times}

\input{math_commands.tex}

\usepackage{hyperref}
\usepackage{url}
\usepackage{graphicx}
\usepackage{multirow} 
\usepackage{booktabs} 
\usepackage{wrapfig}
\usepackage{subcaption}
\usepackage{adjustbox}
\usepackage{xcolor}
\usepackage{colortbl}
\newcommand{\std}[1]{\,{\tiny $\pm$ #1}}
\title{EXIST: Explicit-Guided Spatiotemporal Supervision for EEG Emotion Recognition}

\author{
Mingzhi Wang$^{1}$ \quad Zhiwen Huang$^{1}$ \quad Liling Li$^{1}$  Zhenxi Song$^{1}$ \quad Zhiguo Zhang$^{1}$ \quad Jia Wan$^{1,*}$ \\[4pt]
$^{1}$Harbin Institute of Technology, Shenzhen, China \\
{
{\small $^{*}$Corresponding author.}
}
}

\newcommand{\up}[1]{{\tiny\textcolor{teal}{$\uparrow$#1}}}
\newcommand{\down}[1]{{\tiny\textcolor{red}{$\downarrow$#1}}}
\iclrfinalcopy 
\begin{document}

\maketitle

\begin{abstract}
Emotion recognition in active emotional expression scenarios, such as clinical interviews, relies on audio and video, which provide rich affective cues, but cannot be collected from privacy-sensitive patients. 
EEG offers a privacy-preserving alternative, yet EEG-based emotion recognition falls behind audiovisual systems due to low signal-to-noise ratio and strong inter-subject variability. 
We propose \textbf{explicit-to-implicit supervision}, a distillation paradigm that leverages explicit modalities (video and audio) to supervise the implicit modality (EEG) during training and discards them at inference time. Current distillation methods cause negative transfer in this context because they align features or logits across incompatible spaces, and neglect the spatiotemporal structure of the EEG. Therefore, we propose \textbf{EXIST} (\textit{EXplicit-guided Implicit SpatioTemporal supervision for EEG}), which performs \emph{EEG-native} reasoning using audiovisual signals as structural supervision within the EEG manifold, enabling EEG-to-EEG transfer while avoiding modality conflict. In particular, we design two components: Cortical Dependency Distillation (CDD) and Emotional Dynamics Distillation (EDD). CDD transfers emotion-relevant cortical dependency priors inferred from audiovisual context into EEG-native spatial reasoning, whereas EDD focuses on learning emotionally salient temporal dynamics rather than enforcing direct imitation across modalities.
Experiments on EAV and PME4 demonstrate that EXIST achieves state-of-the-art EEG-only emotion recognition under a subject-independent protocol, outperforming both prior EEG-only and existing cross-modal distillation methods.
\end{abstract}

\section{Introduction}


Automatic emotion recognition has attracted growing interest in affective computing. 
Two modalities are commonly employed. Explicit modalities such as audio and video expose behaviorally observable affective cues, while implicit modalities such as EEG reflect neural substrates of emotion without behavioral expression~\citep{poria2017review,duan2013differential}. These two families have largely evolved in parallel, with multimodal fusion~\citep{zadeh2017tensor} and EEG-based approaches~\citep{zhong2020eeg,ding2025emt} developed independently. While most EEG-based works focus on controlled stimulus-elicitation settings~\citep{koelstra2011deap,zheng2015investigating}, active dialogue scenarios such as clinical interviews, mental health chatbots, and affective tutoring systems are more clinically common~\citep{ringeval2019avec}, in which spontaneous speech and facial expressions provide particularly rich affective cues. Yet the patients most in need of assessment, those with depression, social anxiety, or PTSD, are precisely the most likely to refuse audiovisual recording, creating a clear privacy barrier. 

\begin{figure}[t]
\centering
\includegraphics[width=\textwidth]{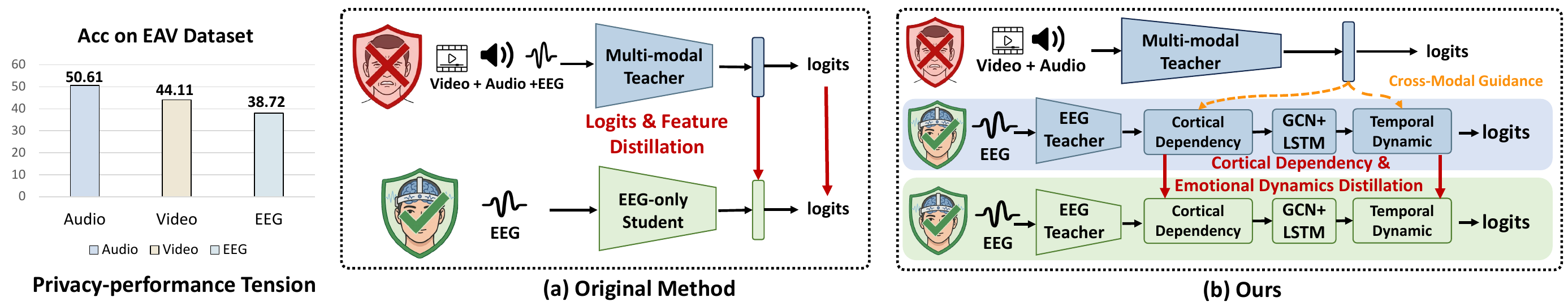}
\caption{\textbf{Left}: Audio \textcolor{black}{(50.61\% Acc.)} and video \textcolor{black}{(44.11\% Acc.)} outperform EEG \textcolor{black}{(38.72\% Acc.)}  on EAV yet cannot be collected from privacy-sensitive patients \textcolor{black}{(see Table~\ref{tab:guidance})}; knowledge distillation \textcolor{black}{mitigates} this by supervising EEG at training time and discarding explicit modalities at inference. \textbf{Right (a)} Conventional methods align features or logits across the modality gap, inducing
negative transfer. \textbf{Right (b)} EXIST uses audiovisual context to guide the EEG
teacher’s cortical dependency prior to and emotional temporal dynamics, which is then distilled into the EEG student via intra-modal EEG-to-EEG transfer.}
\label{fig:Teaser}
\vspace{-18pt}
\end{figure}

EEG mitigates this concern by avoiding directly revealing of identifiable facial and vocal cues, while being collected non-invasively via wearable headsets~\citep{duan2013differential,zheng2015investigating}. Yet, EEG-based recognition falls behind audiovisual systems
(Fig.~\ref{fig:Teaser}, left)~\citep{muhammad2026eeg}, due to low signal-to-noise ratio, strong inter-subject
variability~\citep{ding2025emt,jang2025uncertainty}, and the absence of surface behavioral cues. This motivates a new paradigm: rather than fusing the two modalities, we propose \textbf{explicit-to-implicit supervision}, which exploits the affective cues of explicit modalities (\textit{e.g.} vision and audio) to supervise EEG learning at training and withdraws them at inference.

As shown in Fig.~\ref{fig:Teaser} right, knowledge distillation~\citep{hinton2015distilling} is a natural
mechanism to achieve this, and prior work has explored distilling explicit modality teachers into EEG students~\citep{zhang2022visual,liu2023emotionkd}. However, these methods operate at the feature or logit level (Fig.~\ref{fig:Teaser}~(a)), leaving two unsolved problems. First, EEG occupies a electrode-topology-constrained space~\citep{zhong2020eeg} that is incompatible with explicit-modality embedding spaces, and direct feature or logit alignment causes negative transfer~\citep{mirzadeh2020improved,cho2019efficacy}. Second, existing EEG distillation methods treat EEG as a flat feature vector, discarding both the 
electrodes connectivity and the non-uniform temporal affective saliency~\citep{song2021graph}.

We propose \textbf{EXIST} (\textit{EXplicit-guided Implicit
SpatioTemporal supervision for EEG}), motivated by attention
distillation~\citep{zagoruyko2016paying}. Rather than
replicating teacher features, the student learns \emph{where}
in the cortex and \emph{when} to attend during the expression.
To achieve this, we design a teacher that consists of
an explicit audiovisual stream and an implicit EEG stream
(Fig.~\ref{fig:Teaser}~(b)). Fused audiovisual
representations (\textit{i.e.}, explicit stream) serve as \emph{affective resonance probes}
that guide the EEG teacher's cortical dependency and
emotional dynamics. Then, the EEG student learns to
reproduce through intra-modal distillation. 
Since both the teacher and the student operate in the EEG space, and the audiovisual context serves only as a reference signal, the modality gap is \textcolor{black}{mitigated} by design.
In EXIST, we introduce Cortical Dependency Distillation (CDD) and
Emotional Dynamics Distillation (EDD). CDD transfers
audiovisual guidance into inter-electrode connectivity,
identifying which cortical regions are most relevant to the
expressed emotion. EDD transfers it into temporal attention,
identifying which moments carry the most affective
information. Together, CDD and EDD enable the EEG model to
capture a richer spatiotemporal affective structure than it
could be derived from EEG signals alone. Our main contributions are:

\begin{itemize}
        
    \item We propose EXIST: an explicit-guided spatiotemporal supervision framework that uses auxiliary audiovisual signals as \emph{affective resonance probes} to generate supervision
    targets natively within the EEG space, avoiding cross-modal
    feature alignment.
    
    \item We introduce Cortical Dependency Distillation (CDD) and Emotional Dynamics Distillation (EDD) to transfer cortical dependency priors and emotionally salient temporal dynamics from audiovisual context into EEG-native spatial reasoning.
    

    \item EXIST achieves state-of-the-art performance among all EEG-only and cross-modal distillation methods under a subject-independent protocol, validating the effectiveness of the proposed method on EAV and PME4. 
\end{itemize}

\section{Related Work}

\subsection{Multimodal and EEG-Based Emotion Recognition}
Multimodal emotion recognition typically fuses speech, facial action units, text, and physiological signals~\citep{poria2017review,tsai2019multimodal}. Most benchmarks rely on controlled stimulus-elicitation settings~\citep{koelstra2011deap, yang2024multimodal}, though active dialogue is more clinically relevant~\citep{ringeval2019avec}. On the EEG side, GNN-based methods have shown strong results by modeling electrode topology~\citep{zhong2020eeg,song2021graph}, and domain adaptation has helped with inter-subject variability~\citep{li2019multisource}. However, when EEG is used in multimodal systems, its spatiotemporal structure is largely ignored~\citep{poria2017review}. A further limitation is that most methods assume that all modalities are available at inference time, which is impractical under privacy constraints.

\subsection{Knowledge Distillation and Attention Transfer}
Knowledge distillation~\citep{hinton2015distilling} transfers knowledge from teacher to student via soft label supervision. This idea has been extended to intermediate feature matching~\citep{romero2014fitnets}, relation-based~\citep{park2019relational}, and contrastive~\citep{tian2019contrastive} objectives. In the EEG emotion recognition domain, EmotionKD~\citep{liu2023emotionkd} applies cross-modal distillation across physiological signals, but operates at the feature level and does not solve the modality gap. Attention transfer~\citep{zagoruyko2016paying} distills attention maps rather than features or logits, letting the student learn \emph{where} to attend without replicating the full representation of the teacher. This has proven effective in Transformer-based models, including self-attention distillation for task-agnostic compression~\citep{wang2020minilm} and vision transformers~\citep{li2024surprising}. For EEG, however, attention transfer faces a structural problem.  Attention maps from speech or video encoders are defined over their own feature spaces and do not map onto the EEG's electrode graph or temporal windows~\citep{zhong2020eeg}. 
Rather than borrowing attention maps from explicit modalities, we compute attention targets directly in the EEG space as cross-modal affinities between audiovisual features and each electrode or temporal window. The student, therefore, remains aligned with EEG's own structure while still benefiting from explicit-modality guidance.

\section{Methodology}

Cross-modal distillation provides a privacy-preserving way to leverage audiovisual teachers for EEG emotion recognition, but aligning EEG representations with audiovisual features or logits causes negative transfer due to the modality gap. We propose EXIST, which \textcolor{black}{mitigates} this through EEG-to-EEG knowledge transfer. Audiovisual context supervises EEG-native attention entirely within the EEG space via Cortical Dependency Distillation (CDD) and Emotional Dynamics Distillation (EDD), capturing which cortical regions and temporal moments of the EEG are most relevant to emotion.

\subsection{EXIST: EXplicit-guided Implicit SpatioTemporal Supervision}
\begin{figure}[t]
\centering
\includegraphics[width=\textwidth]{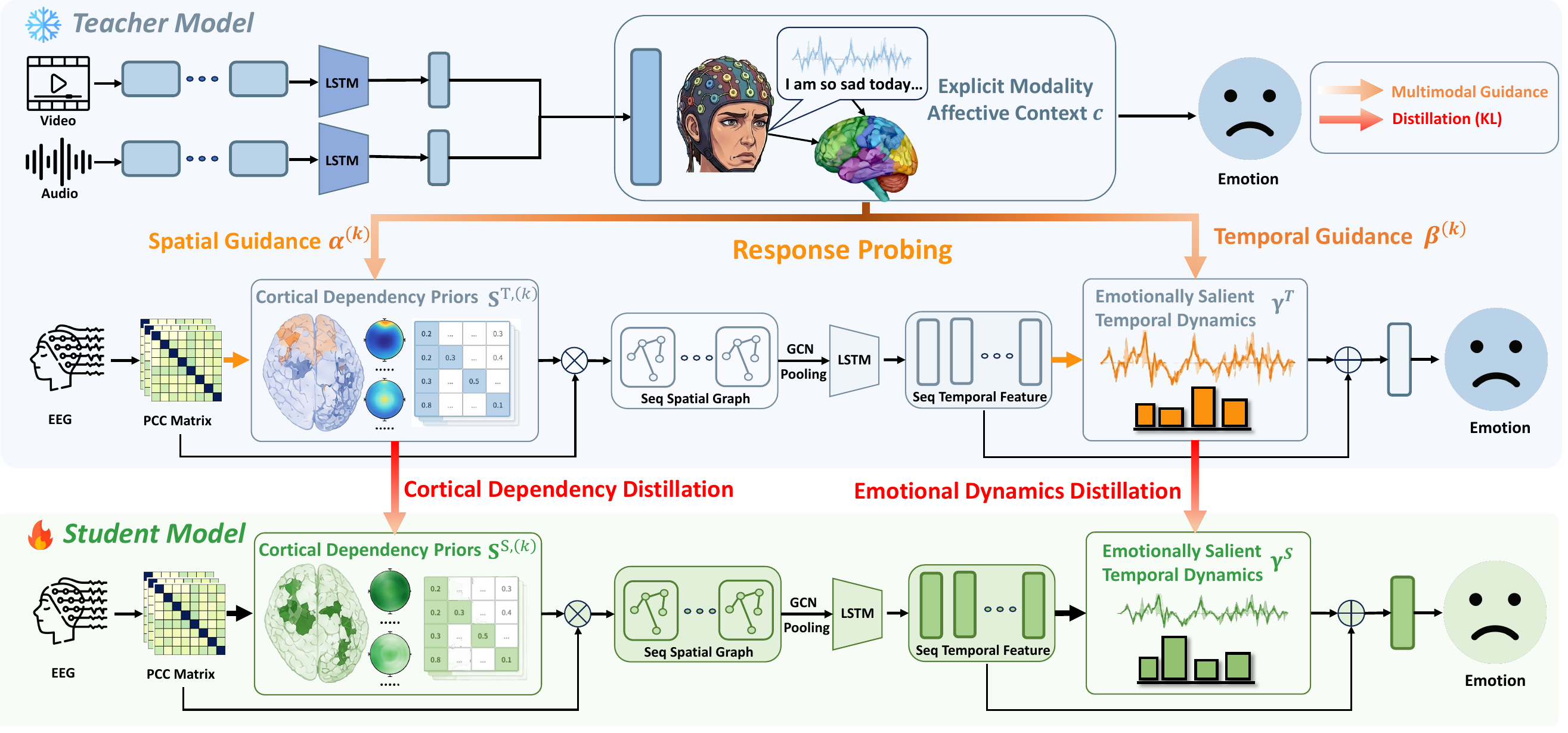}
\caption{Overview of \textbf{EXIST}. The explicit stream
encodes audio and video into affective context $\mathbf{c}$,
which guides the EEG teacher to produce cortical dependency
and emotional dynamics supervision via CDD and EDD. The EEG
student learns to reproduce these supervision signals through
KL distillation. At inference, the explicit stream and EEG
teacher are discarded.}
\label{fig:framework}
\vspace{-12pt}
\end{figure}

As illustrated in Fig.~\ref{fig:framework}, EXIST follows a two-stream teacher--student design. The explicit stream (Audio \& Video Teacher) encodes audiovisual signals into an affective context $\mathbf{c}$, which guides the EEG teacher to produce AV-informed guidance along spatial and temporal dimensions: cortical dependency across electrodes and emotional dynamics across temporal windows. The EEG student then learns to reproduce these distributions through distillation, without any access to the context $\mathbf{c}$ at
inference. 
Unlike conventional cross-modal distillation, which suffers from a modality gap, both teacher and student operate in the EEG space, and $\mathbf{c}$ serves only as a reference signal. 
We partition EEG signal into $K$ non-overlapping temporal windows, each modeled as a spatial graph $\mathcal{G}^{(k)} =
(\mathcal{V}, \mathbf{X}^{(k)}, \mathbf{A}^{(k)})$, where $\mathcal{V}=\{v_1,\ldots,v_N\}$ is the electrode set, $\mathbf{X}^{(k)}\in\mathbb{R}^{N\times T_w}$ is the EEG signal, and $\mathbf{A}^{(k)}\in\mathbb{R}^{N\times N}$ is the inter-electrode adjacency. 

\paragraph{Explicit stream (Audio \& Video Teacher).}
Audio $\mathbf{a}$ and video $\mathbf{v}$ are encoded by modality-specific BiLSTMs with attention pooling, then fused via a linear projection with ReLU into an affective context $\mathbf{c}\in\mathbb{R}^{d}$, which serves as the affective resonance probe for CDD and EDD. The explicit stream predicts the emotion label $\hat{y}^{\text{AV}}$ from $\mathbf{c}$.

\paragraph{Implicit stream (EEG Teacher).}
The EEG teacher processes EEG with audiovisual guidance from
$\mathbf{c}$ at both the cortical dependency and emotional
dynamics steps. At the cortical dependency step, $\mathbf{c}$
acts as a query in a cross-attention operation over electrode
features, producing per-electrode resonance scores that
modulate the GCN adjacency $\mathbf{A}^{(k)}$ and yield the
cortical dependency matrix $\mathbf{S}^{T,(k)}$. Node
features are then aggregated by the GCN and converted into
window summaries $\mathbf{s}^{(k)}$. At the emotional
dynamics step, a BiLSTM encodes $\{\mathbf{s}^{(k)}\}$ into
hidden states $\{\mathbf{h}^{(k)}\}$, and $\mathbf{c}$ again
acts as a query over window hidden states to produce resonance
scores that modulate the emotional dynamics weights
$\bm{\gamma}^T\in\Delta^{K-1}$. The trial-level
representation $\mathbf{z}^T=\sum_k\gamma^T_k\,\mathbf{h}^{(k)}$
is passed to a classifier to predict $\hat{y}^{T}$.

\paragraph{EEG student.}
The EEG student shares the same architecture as the teacher
but has no access to $\mathbf{c}$. Its cortical dependency
matrix $\mathbf{S}^{S,(k)}$ is derived from self-attention
over electrode features, and its emotional dynamics weights
$\bm{\gamma}^S$ are from self-attention over window
hidden states. 
During training, KL distillation encourages the student to
match the teacher's AV-guided distributions,
$\mathbf{S}^{S,(k)}\!\to\!\mathbf{S}^{T,(k)}$ and
$\bm{\gamma}^S\!\to\!\bm{\gamma}^T$, so that the student
learns which cortical regions and which temporal moments are
most relevant to emotion without access to explicit-modality
signals.

\subsection{Structural Dynamics Distillation}
\label{sec:sdm}

EEG exhibits rich spatial structure across electrodes and temporal dynamics across windows, yet existing distillation methods flatten it into vectors and ignore both. We address this with CDD and EDD, which use audiovisual context $\mathbf{c}$ to guide the cortical dependency across electrodes and emotional dynamics across windows, which the student then learns to reproduce through distillation.

\subsubsection{Cortical Dependency Distillation (CDD)}
\begin{figure}[t]
\centering
\includegraphics[width=\textwidth]{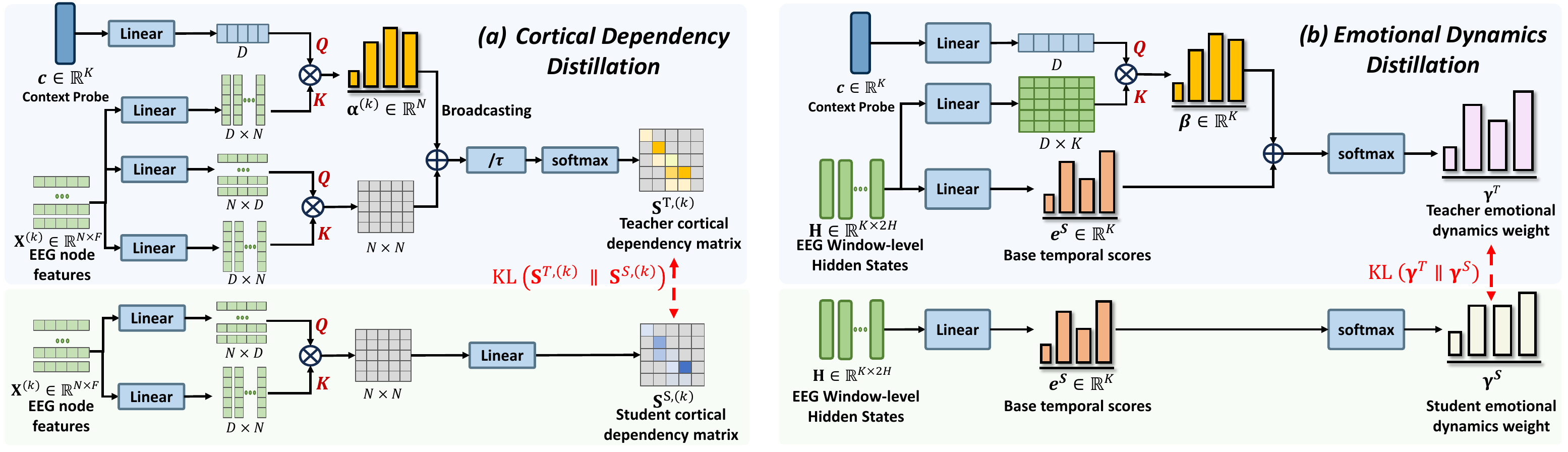}
\caption{Details of CDD and EDD. CDD injects an AV-guided
per-electrode resonance score into the cortical dependency
matrix, directing inter-electrode connectivity toward
emotion-relevant cortical regions. EDD injects an AV-guided
per-window resonance score into the emotional dynamics
weight, shifting the distribution toward emotionally salient
temporal windows.}
\label{fig:Details}
\vspace{-12pt}
\end{figure}

CDD leverages cross-modal supervision to model connectivity across electrodes, capturing how teacher signals reshape spatial EEG activations to identify where in the cortex emotions are expressed. It implements cross-modal electrode resonance. For each temporal window $k$, it computes a resonance score for each electrode by measuring the affinity between the affective context $\mathbf{c}$ and the electrode's local EEG feature. These scores are added to the cortical dependency matrix $\mathbf{S}^{T,(k)}$ of the EEG teacher, steering inter-electrode connectivity toward emotion-relevant cortical regions. The student then learns to reproduce this connectivity pattern through KL distillation, without any cross-modal feature alignment. Fig.~\ref{fig:Details} (a) illustrates the detailed design of the CDD.

\paragraph{Student Cortical Dependency.}
For window $k$ with node features $\mathbf{X}^{(k)} \in
\mathbb{R}^{N \times F}$, the student computes a cortical
dependency matrix via two linear projections and a
scaled dot-product attention:
\begin{equation}
\mathbf{S}^{S,(k)}
=
\mathrm{softmax}_{\mathrm{row}}\!\left(
\frac{
\left(\mathbf{X}^{(k)}\mathbf{W}_1^\top\right)
\left(\mathbf{X}^{(k)}\mathbf{W}_2^\top\right)^\top
}{
\tau
}
\right)
\in\mathbb{R}^{N\times N},
\label{eq:student_spatial}
\end{equation}
where $\mathbf{W}_1, \mathbf{W}_2 \in \mathbb{R}^{d_s \times F}$
are learnable and $\tau > 0$ controls the sharpness of the
distribution.

\paragraph{Teacher Cortical Dependency.}
The teacher augments the same dot-product with an AV-guided
per-electrode resonance score. Using $\mathbf{c}$ as a query
and each electrode's feature as a key:
\begin{equation}
\alpha^{(k)}_i = \left(\mathbf{W}_q\,\mathbf{c}\right)^\top
\left(\mathbf{W}_{k}^{\prime}\,\mathbf{x}^{(k)}_i\right),
\quad i = 1,\ldots,N,
\label{eq:av_node_bias}
\end{equation}
where $\mathbf{W}_q \in \mathbb{R}^{d_s \times d}$ and
$\mathbf{W}_{k}^{\prime} \in \mathbb{R}^{d_s \times F}$ are
learnable linear projections. Broadcasting $\bm{\alpha}^{(k)}$
as a column-wise offset yields  teacher cortical dependency matrix:
\begin{equation}
\mathbf{S}^{T,(k)}
=
\mathrm{softmax}_{\mathrm{row}}\!\left(
\frac{
\left(\mathbf{X}^{(k)}\mathbf{W}_1^\top\right)
\left(\mathbf{X}^{(k)}\mathbf{W}_2^\top\right)^\top
+
\mathbf{1}_N{\bm{\alpha}^{(k)}}^\top
}{
\tau
}
\right)
\in\mathbb{R}^{N\times N}.
\label{eq:teacher_spatial}
\end{equation}
$\alpha_i^{(k)}$ reflects how strongly electrode $i$ resonates
with $\mathbf{c}$. Adding $\alpha_i^{(k)}$ to the $i$-th column
of $\mathbf{S}^{T,(k)}$ uniformly increases the attention that
all other electrodes pay to electrode $i$, making it a more
influential hub when it is affectively salient. This column-wise
propagation directs the graph topology toward emotion-relevant
cortical regions without modifying each pairwise relationship
independently.
The final adjacency combines the cortical dependency matrix with a
Pearson Correlation Coefficient (PCC) prior
$\mathbf{P}\in\mathbb{R}^{N\times N}$, whose construction is detailed
in Appendix~\ref{sec:PCC}:
\begin{equation}
\mathbf{A}^{M,(k)}
=
\mathbf{S}^{M,(k)} \odot \mathrm{ReLU}(\mathbf{P}) + \mathbf{I},
\qquad M\in\{T,S\},
\label{eq:adjacency}
\end{equation}
where $M=T$ and $M=S$ denote the teacher and student, respectively. \textcolor{black}{
The ReLU operation retains non-negative electrode
correlations, providing a non-negative spatial
prior for degree-normalized graph convolution.} Each adjacency matrix is degree-normalized to
$\hat{\mathbf{A}}^{M,(k)}$ and passed through two GCN
layers~\citep{kipf2017semi}. The resulting node representations are flattened across the $N$
electrodes to obtain the window-level representation
$\mathbf{s}^{(k)} \in \mathbb{R}^{N d_{\mathrm{out}}}$.

\paragraph{CDD Loss.}
Both $\mathbf{S}^{T,(k)}$ and $\mathbf{S}^{S,(k)}$ are
row-stochastic matrices, each row forming a probability
distribution over the $N$ electrodes. We align them by
minimizing the average per-row KL divergence:
\begin{equation}
\mathcal{L}_{\text{cdd}} = \frac{1}{BKN}\sum_{b=1}^{B}
\sum_{k=1}^{K}\sum_{i=1}^{N}
\mathrm{KL}\!\left(\mathbf{S}^{T,(k)}_{b,i,:} \;\Big\|\;
\mathbf{S}^{S,(k)}_{b,i,:}\right),
\label{eq:cdd_loss}
\end{equation}
where $B$ is the batch size. This transfers cortical dependency
supervision from teacher to student without any cross-modal
feature alignment.

\subsubsection{Emotional Dynamics Distillation (EDD)}
\label{sec:edd}

EDD models emotional dynamics by reweighting the EEG teacher's
attention across temporal windows under audiovisual guidance.
For each window, $\mathbf{c}$ queries the window's EEG hidden
state through cross-attention to compute a per-window resonance
score. These scores are added to the EEG teacher's emotional
dynamics weights, shifting the distribution toward windows most
consistent with the audiovisual emotional content. The student
then learns to reproduce this weighting through KL distillation,
localizing \emph{when} emotion is expressed within the
EEG representational space. Fig.~\ref{fig:Details} (b)
illustrates the detailed design.

\paragraph{Student Emotional Dynamics.}
The BiLSTM encodes $\{\mathbf{s}^{(k)}\}$ into hidden states
$\mathbf{H}\in\mathbb{R}^{K\times 2H}$. The student scores each
window via additive attention~\citep{bahdanau2014neural}:
\begin{equation}
e^S_k = \mathbf{v}^\top \tanh\!\left(\mathbf{W}_t\,
\mathbf{h}^{(k)}\right), \qquad \bm{\gamma}^S =
\mathrm{softmax}(\mathbf{e}^S) \in \mathbb{R}^K,
\label{eq:student_temporal}
\end{equation}
where $\mathbf{W}_t\in\mathbb{R}^{2H\times 2H}$ and
$\mathbf{v}\in\mathbb{R}^{2H}$ are learnable. $\bm{\gamma}^S$
are the student's emotional dynamics weights, and the final
EEG representation is
$\mathbf{z}=\sum_k\gamma^S_k\,\mathbf{h}^{(k)}$.

\paragraph{Teacher Emotional Dynamics.}
The teacher augments the same additive score with an AV-guided
window resonance bias computed via cross-attention between
$\mathbf{c}$ and each window's hidden state:
\begin{equation}
\beta_k = \left(\mathbf{W}_q\,\mathbf{c}\right)^\top
\left(\mathbf{W}_{k}^{\prime\prime}\,\mathbf{h}^{(k)}\right),
\qquad
\bm{\gamma}^T = \mathrm{softmax}(\mathbf{e}^T+\bm{\beta})
\in\mathbb{R}^K,
\label{eq:av_window_bias}
\end{equation}
where $\mathbf{e}^T$ denotes the teacher's own temporal scores,
computed in the same manner as the student's temporal scores
$\mathbf{e}^S$ in Eq.~\eqref{eq:student_temporal}; $\mathbf{W}_q \in \mathbb{R}^{d_s \times d}$ and
$\mathbf{W}_{k}^{\prime\prime}\in\mathbb{R}^{d_s\times 2H}$
are learnable linear projections. $\bm{\gamma}^T$ are the
teacher's emotional dynamics weights. $\beta_k$ shifts their
distribution toward windows whose EEG activity is most
consistent with the audiovisual emotional content. 

\paragraph{EDD Loss.}
Both $\bm{\gamma}^T$ and $\bm{\gamma}^S$ are $K$-dimensional
probability distributions over the same temporal windows.
We align them by minimizing their KL divergence:
\begin{equation}
\mathcal{L}_{\text{edd}} =
\mathrm{KL}\!\left(\bm{\gamma}^T\;\Big\|\;\bm{\gamma}^S\right).
\label{eq:edd_loss}
\end{equation}
This encourages the student to assign higher weights to the most emotionally informative windows.

\subsection{Training Objective}
First, the explicit stream and EEG teacher are jointly trained:
\begin{equation}
\mathcal{L}_{\text{T}} =
\mathcal{L}^{\text{AV}}_{\text{cls}} +
\mathcal{L}^{T}_{\text{cls}},
\end{equation}
ensuring $\mathbf{c}$ captures genuine affective content and
the EEG teacher produces meaningful cortical dependency and
emotional dynamics distributions for distillation. Then, the teacher is frozen, and the EEG student is trained with:
\begin{equation}
\mathcal{L}_{\text{S}} = \mathcal{L}^{S}_{\text{cls}} +
\lambda_{\text{cdd}}\,\mathcal{L}_{\text{cdd}} +
\lambda_{\text{edd}}\,\mathcal{L}_{\text{edd}},
\end{equation}
where $\mathcal{L}^{S}_{\text{cls}}$ is the student
classification loss, and $\lambda_{\text{cdd}},
\lambda_{\text{edd}} > 0$ balance the two distillation terms.

\section{Experiments}
\label{sec:experiments}

\subsection{Datasets and Experimental Setup}

We evaluate EXIST on two active-speaking emotion datasets. The EAV dataset~\citep{lee2024eav} contains multimodal recordings from 42 participants across five emotion categories (\textit{Neutral}, \textit{Anger}, \textit{Happiness}, \textit{Sadness}, and \textit{Calmness}), with audio, video, and EEG captured simultaneously. Speaking segments are extracted and partitioned into non-overlapping 5-second windows as trial-level inputs. The PME4 dataset~\citep{chen2022emotion} contains synchronized audio
and EEG recordings from 11 participants under the same active speaking condition. We select four emotion categories
(\textit{Happy}, \textit{Anger}, \textit{Fear}, and \textit{Sad}) for evaluation. \textcolor{black}{EEG signals are preprocessed into differential entropy (DE)
features~\citep{duan2013differential} as node-level inputs,
\textcolor{black}{using five frequency bands for EAV
and four for PME4.}} We perform three random
subject-independent splits with an approximately 6:2:2
training/validation/test ratio and three training seeds per split,
while keeping all samples from each subject within the same split.
We report the mean and standard deviation of accuracy (Acc) and
weighted F1-score (F1) over the resulting nine runs. All experiments
are implemented in PyTorch and trained on an NVIDIA GeForce RTX 5090
GPU using the Adam optimizer with a learning rate of
$5\times10^{-4}$ and a batch size of 64.

\subsection{Overall Evaluation}
\paragraph{Comparison with EEG-only Baselines.}
Table~\ref{tab:eeg_only_baseline} compares EXIST with
representative EEG-only methods under the cross-subject protocol.
On EAV, EXIST outperforms all baselines, surpassing
the strongest competitor DGCNN by 1.66\% in accuracy. On PME4,
most baselines perform near chance level, likely due to the limited
number of EEG electrodes (8 channels) and the resulting low signal
quality, which makes cross-subject generalization particularly
challenging. EXIST still achieves the best performance on PME4,
demonstrating that explicit-modality guidance provides
discriminative structure even under degraded EEG conditions.

\begin{table}[t]
\centering
\small
\setlength{\tabcolsep}{2pt}
\renewcommand{\arraystretch}{1.08}


\caption{Comparison with EEG-only baselines on EAV and PME4 under
the cross-subject setting.$\dagger$ indicates knowledge
distillation from explicit modalities during training. Best results
are in bold.}
\label{tab:eeg_only_baseline}

\begin{tabular}{@{}llcc|cc@{}}
\toprule
\multirow{2}{*}{Method} & \multirow{2}{*}{Venue} &
\multicolumn{2}{c|}{EAV} & \multicolumn{2}{c}{PME4} \\
\cmidrule(lr){3-4} \cmidrule(lr){5-6}
& & Acc & F1 & Acc & F1 \\
\midrule

EEGNet~\citep{lawhern_eegnet_2018}
& JNE'18
& $38.41$\std{2.59}
& $35.16$\std{4.22}
& $27.15$\std{0.35}
& $26.82$\std{0.21} \\

DGCNN~\citep{song2018eeg}
& TAFFC'18
& $39.83$\std{2.37}
& $38.40$\std{2.18}
& $24.18$\std{0.43}
& $15.90$\std{4.59} \\

RGNN~\citep{zhong2020eeg}
& TAFFC'20
& $31.57$\std{3.96}
& $24.95$\std{5.58}
& $23.15$\std{2.35}
& $15.05$\std{2.12} \\

EEGFormer~\citep{wan2023eegformer}
& FN'23
& $38.08$\std{0.48}
& $35.58$\std{0.82}
& $25.15$\std{0.15}
& $16.90$\std{1.70} \\

LaBraM~\citep{jiang_large_2024}
& ICLR'24
& $30.76$\std{0.57}
& $30.98$\std{0.71}
& $24.38$\std{1.62}
& $16.21$\std{1.01} \\

iTransformer~\citep{liu2024itransformer}
& ICLR'24
& $30.81$\std{0.69}
& $28.04$\std{0.29}
& $25.78$\std{0.28}
& $20.94$\std{2.98} \\

DMMR~\citep{wang2024dmmr}
& AAAI'24
& $39.29$\std{2.69}
& $38.72$\std{2.29}
& $23.66$\std{0.41}
& $20.31$\std{0.26} \\

EMT~\citep{ding2025emt}
& TNNLS'25
& $35.67$\std{1.12}
& $33.92$\std{0.79}
& $28.39$\std{0.39}
& $27.05$\std{1.94} \\

STRFL~\citep{hu_strflnet_2025}
& TAFFC'25
& $31.23$\std{0.29}
& $24.22$\std{2.11}
& $25.59$\std{0.09}
& $16.67$\std{0.34} \\

EEG-SCMM~\citep{liu_eeg-scmm_2025}
& ACM MM'25
& $39.52$\std{1.11}
& $38.77$\std{1.03}
& $29.03$\std{0.67}
& $26.83$\std{0.68} \\

\midrule
Ours$^\dagger$
& --
& $\mathbf{41.49}$\std{2.33}
& $\mathbf{40.04}$\std{1.42}
& $\mathbf{31.03}$\std{0.29}
& $\mathbf{29.93}$\std{0.26} \\

\bottomrule
\end{tabular}
\vspace{-8pt}
\end{table}

\begin{table}[t]
\centering
\footnotesize
\setlength{\tabcolsep}{0.8pt}
\renewcommand{\arraystretch}{1.08}
\caption{Comparison with conventional knowledge distillation methods
under the same teacher--student backbones, cross-subject protocol,
and EEG-only inference. Best results are in bold.}
\label{tab:main_results_kd}

\begin{adjustbox}{max width=\columnwidth}
\begin{tabular}{@{}llcc|cc@{}}
\toprule
\multirow{2}{*}{Method} & \multirow{2}{*}{Venue} &
\multicolumn{2}{c|}{EAV} & \multicolumn{2}{c}{PME4} \\
\cmidrule(lr){3-4} \cmidrule(lr){5-6}
& & Acc & F1 & Acc & F1 \\
\midrule

Student w/o KD
& --
& $38.72$\std{2.58}
& $38.04$\std{2.55}
& $27.76$\std{0.24}
& $26.81$\std{0.33} \\

\midrule

KD~\citep{hinton2015distilling}
& NeurIPS'14
& $37.95$\std{3.22}\down{0.77}
& $35.57$\std{2.47}\down{2.47}
& $28.41$\std{0.16}\up{0.65}
& $23.47$\std{3.79}\down{3.34} \\

FitNets~\citep{romero2014fitnets}
& ICLR'15
& $38.67$\std{2.06}\down{0.05}
& $37.02$\std{0.66}\down{1.02}
& $28.66$\std{1.59}\up{0.90}
& $22.27$\std{1.27}\down{4.54} \\

NST~\citep{huang2017like}
& ArXiv'17
& $36.98$\std{3.99}\down{1.74}
& $34.75$\std{4.68}\down{3.29}
& $26.40$\std{2.60}\down{1.36}
& $21.99$\std{0.15}\down{4.82} \\

EmotionKD~\citep{liu2023emotionkd}
& ACM MM'23
& $39.78$\std{1.41}\up{1.06}
& $39.34$\std{1.42}\up{1.30}
& $27.16$\std{0.66}\down{0.60}
& $26.91$\std{1.24}\up{0.10} \\

CDGKD~\citep{wu2025cross}
& IJCAI'25
& $38.27$\std{2.39}\down{0.45}
& $38.84$\std{2.18}\up{0.80}
& $25.53$\std{1.28}\down{2.23}
& $22.28$\std{2.79}\down{4.53} \\

AMBOKD~\citep{li2025adaptive}
& TNNLS'25
& $38.35$\std{1.97}\down{0.37}
& $37.89$\std{1.75}\down{0.15}
& $27.28$\std{1.22}\down{0.48}
& $21.30$\std{1.35}\down{5.51} \\

CMCRD~\citep{kan2026cmcrd}
& TAFFC'26
& $39.53$\std{2.12}\up{0.81}
& $39.06$\std{1.77}\up{1.02}
& $24.91$\std{0.09}\down{2.85}
& $12.31$\std{2.45}\down{14.50} \\

\midrule

\textbf{Ours}
& --
& $\mathbf{41.49}$\std{2.33}\up{2.77}
& $\mathbf{40.04}$\std{1.42}\up{2.00}
& $\mathbf{31.03}$\std{0.29}\up{3.27}
& $\mathbf{29.93}$\std{0.26}\up{3.12} \\

\bottomrule
\end{tabular}
\end{adjustbox}

\vspace{-10pt}
\end{table}

\paragraph{Comparison with Knowledge Distillation Baselines.}
Table~\ref{tab:main_results_kd} compares EXIST with
conventional distillation methods under the same teacher
and student backbone, including general methods KD~\citep{
hinton2015distilling}, FitNets~\citep{romero2014fitnets},
and NST~\citep{huang2017like}, and physiological signal
methods EmotionKD~\citep{liu2023emotionkd}, CDGKD~\citep{
wu2025cross}, AMBOKD~\citep{li2025adaptive}, and CMCRD~\citep{
kan2026cmcrd}. Many conventional distillation methods exhibit negative
transfer, especially on PME4, where most methods degrade
one or both metrics relative to the no-distillation
baseline. Although several methods provide modest
improvements on individual metrics, none consistently
improves both accuracy and F1 across the two datasets.
In contrast, EXIST consistently improves the baseline,
gaining +2.77\% accuracy and +2.00\% F1 on EAV, and
+3.27\% accuracy and +3.12\% F1 on PME4. This confirms
that effective distillation in this setting benefits from
supervision signals defined natively within the EEG space,
including cortical dependency and emotional dynamics,
rather than conventional feature- or logit-level targets.

\subsection{Ablation Study and Analysis}

\begin{wraptable}{r}{0.42\textwidth}
\vspace{-10pt}
\centering
\footnotesize
\setlength{\tabcolsep}{3.5pt}
\renewcommand{\arraystretch}{1.08}

\caption{Ablation on CDD and EDD on EAV.}
\label{tab:ablation}

\begin{tabular}{@{}cc|cc@{}}
\toprule
CDD & EDD & Acc (\%) & F1 (\%) \\
\midrule
 & 
 & 38.72\std{2.58}
 & 38.04\std{2.55} \\

\checkmark &
 & 41.03\std{3.03}
 & 39.99\std{2.70} \\

 & \checkmark
 & 40.54\std{1.80}
 & 39.87\std{1.46} \\

\checkmark & \checkmark
 & \textbf{41.49}\std{2.33}
 & \textbf{40.04}\std{1.42} \\
\bottomrule
\end{tabular}

\vspace{-7pt}
\end{wraptable}

\paragraph{Contribution of CDD and EDD.}
Table~\ref{tab:ablation} isolates the contribution of each distillation
module on EAV. CDD alone yields +2.31\% in accuracy and +1.95\% in F1,
confirming that directing inter-electrode connectivity toward
emotion-relevant cortical regions provides discriminative structure
beyond what EEG encodes by itself. EDD alone contributes a comparable
+1.82\% in accuracy and +1.83\% in F1, showing that localizing
emotionally relevant temporal segments is equally important. Combining
both modules achieves the best result, +2.77\% in accuracy and +2.00\%
in F1. This demonstrates that CDD and EDD are complementary. CDD
answers \emph{where} in the cortex and EDD answers \emph{when} the
representation reflects emotions from EEG data. Together they capture
the full spatiotemporal structure that explicit-modality guidance
reveals.

\begin{wraptable}{r}{0.49\textwidth}
\vspace{-5pt}
\centering
\footnotesize
\setlength{\tabcolsep}{2.7pt}
\renewcommand{\arraystretch}{1.06}

\caption{Effect of distillation supervision target on EAV.
MM = Multimodal teacher, EEG-T = EEG teacher.}
\label{tab:supervision_target}

\begin{tabular}{@{}llcc@{}}
\toprule
Method & Teacher & Acc (\%) & F1 (\%) \\
\midrule

EEG student
& --
& 38.72\std{2.58}
& 38.04\std{2.55} \\

\midrule

\multirow{2}{*}{KD}
& MM
& 37.95\std{3.22}
& 35.57\std{2.47} \\

& EEG-T
& 38.45\std{2.79}
& 36.96\std{2.67} \\[1pt]

\multirow{2}{*}{FitNets}
& MM
& 38.67\std{2.06}
& 37.02\std{0.66} \\

& EEG-T
& 39.69\std{2.45}
& 37.85\std{2.05} \\[1pt]

\multirow{2}{*}{NST}
& MM
& 36.98\std{3.99}
& 34.75\std{4.68} \\

& EEG-T
& 38.55\std{2.11}
& 37.60\std{1.76} \\

\midrule

\textbf{Ours}
& EEG-T
& \textbf{41.49}\std{2.33}
& \textbf{40.04}\std{1.42} \\

\bottomrule
\end{tabular}

\vspace{-8pt}
\end{wraptable}

\paragraph{Effect of Distillation Supervision Target.}
Table~\ref{tab:supervision_target} examines two design
choices: the teacher source and the distillation target.
Switching from a multimodal teacher to an AV-guided EEG
teacher consistently improves all three baseline methods,
confirming that reducing the modality gap at the teacher
side reduces negative transfer. However, even with the EEG
teacher, all three methods remain close to or marginally
above the no-distillation baseline, showing that feature-
and logit-level targets are insufficient even when the
modality gap is partially addressed. EXIST addresses this
by supervising cortical dependency and emotional dynamics
natively within the EEG space, achieving 41.49\% accuracy and 40.04\% F1,
surpassing the strongest EEG-teacher baseline by 1.80\%
accuracy and 2.19\% F1.

\paragraph{Effect of Explicit Guidance.}
Table~\ref{tab:guidance} reports the effect of AV guidance on the EEG teacher. \textcolor{black}{
The Audio and Video teachers are independently trained
using modality-specific BiLSTM encoders, providing
single-modality baselines. }Without any guidance, the EEG teacher reduces to a standard EEG-only model, achieving 38.72\% acc on EAV and 27.76\% on PME4. Using spatial and temporal guidance bring the EEG teacher to 50.33\% on EAV and 35.51\% on PME4, closing much of the gap to the AV teacher upper bound. This confirms that $\mathbf{c}$ effectively steers EEG attention toward emotion-relevant structure that EEG signals alone cannot identify.

\begin{table}[h]
\centering
\small
\setlength{\tabcolsep}{5pt}
\renewcommand{\arraystretch}{1.1}

\caption{Effect of explicit guidance on EEG representation quality.
$\dagger$ indicates audio and visual modalities are used at
inference.}
\label{tab:guidance}

\begin{tabular}{lllll}
\toprule
\multirow{2}{*}{Method} & \multicolumn{2}{c}{EAV} &
\multicolumn{2}{c}{PME4} \\
\cmidrule(lr){2-3} \cmidrule(lr){4-5}
& Acc (\%) & F1 (\%) & Acc (\%) & F1 (\%) \\
\midrule

\textcolor{black}{AV teacher$^\dagger$}
& \textcolor{black}{53.59\std{3.05}}
& \textcolor{black}{53.01\std{3.93}}
& --
& -- \\

\textcolor{black}{Audio teacher$^\dagger$}
& \textcolor{black}{50.61\std{0.63}}
& \textcolor{black}{49.84\std{0.89}}
& \textcolor{black}{37.43\std{2.57}}
& \textcolor{black}{33.60\std{0.57}} \\

\textcolor{black}{Video teacher$^\dagger$}
& \textcolor{black}{44.11\std{2.65}}
& \textcolor{black}{43.30\std{3.57}}
& --
& -- \\

\midrule

EEG teacher w/o guidance
& 38.72\std{2.58}
& 38.04\std{2.55}
& 27.76\std{0.24}
& 26.81\std{0.33} \\

EEG teacher w/ guidance$^\dagger$
& 50.33\std{2.65}\up{11.61}
& 48.91\std{4.27}\up{10.87}
& 35.51\std{3.99}\up{7.75}
& 32.58\std{2.01}\up{5.77} \\

\bottomrule
\end{tabular}
\end{table}
\vspace{-10pt}

\begin{figure}[t]
\centering
\includegraphics[width=\textwidth]{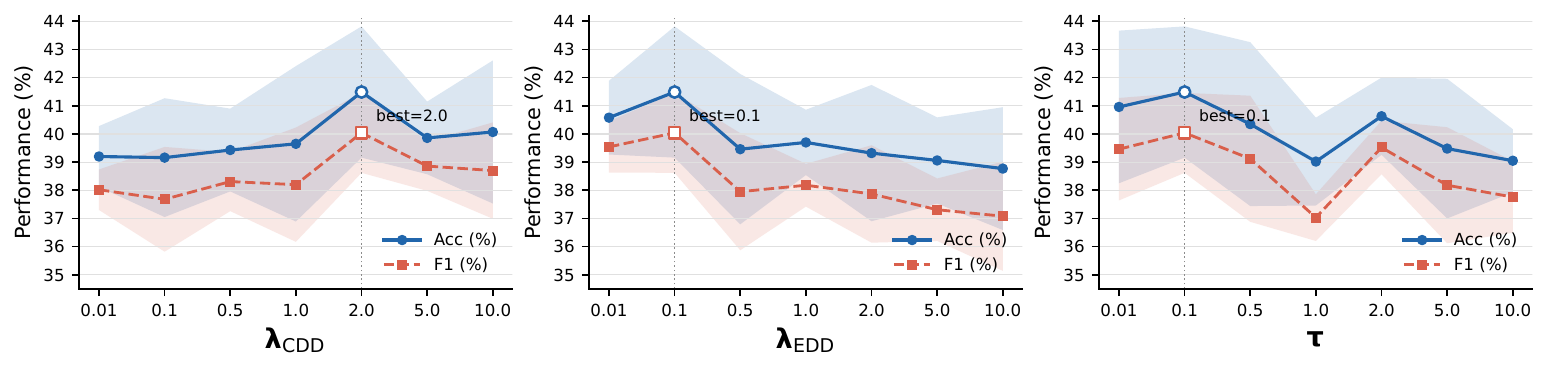}
\vspace{-18pt}
\caption{Sensitivity analysis of hyperparameters on EAV.}
\label{fig:hparam}
\vspace{-12pt}
\end{figure}
\paragraph{Hyperparameter Analysis.}
Fig.~\ref{fig:hparam} reports the sensitivity of EXIST to
three key hyperparameters on EAV. $\lambda_{\text{cdd}}$
peaks at 2.0, where moderate CDD supervision is beneficial
but overly large weights suppress the student's own cortical
dependency learning. $\lambda_{\text{edd}}$ is optimal at
0.1. The attention temperature $\tau$ is best at 0.1,
producing sharp distributions that concentrate on
emotion-relevant electrodes; larger values
reduce discriminability.

\begin{figure}[t]
\centering
\begin{subfigure}{0.50\textwidth}
    \centering
    \includegraphics[width=\textwidth]{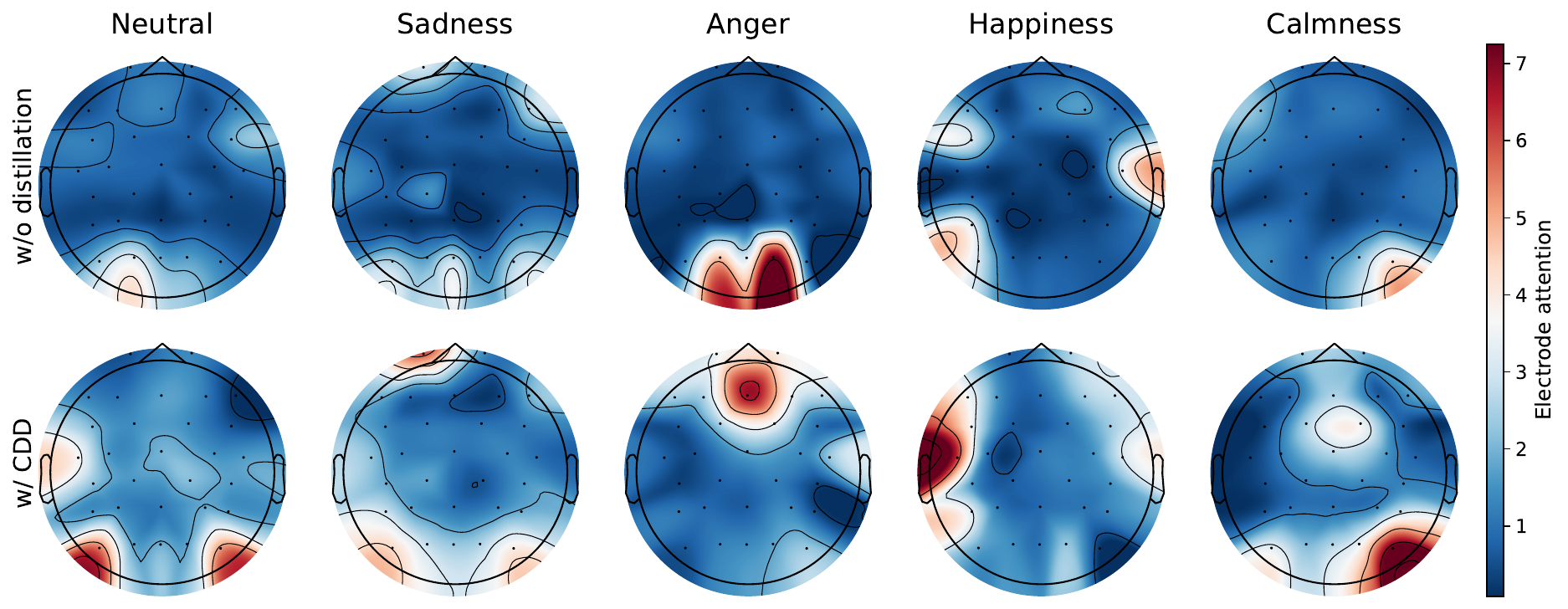}
    \caption{Scalp topographic maps across five emotion categories, without (top) and with(bottom) CDD.}
    \label{fig:topomap}
\end{subfigure}
\hfill
\begin{subfigure}{0.48\textwidth}
    \centering
    \includegraphics[width=\textwidth]{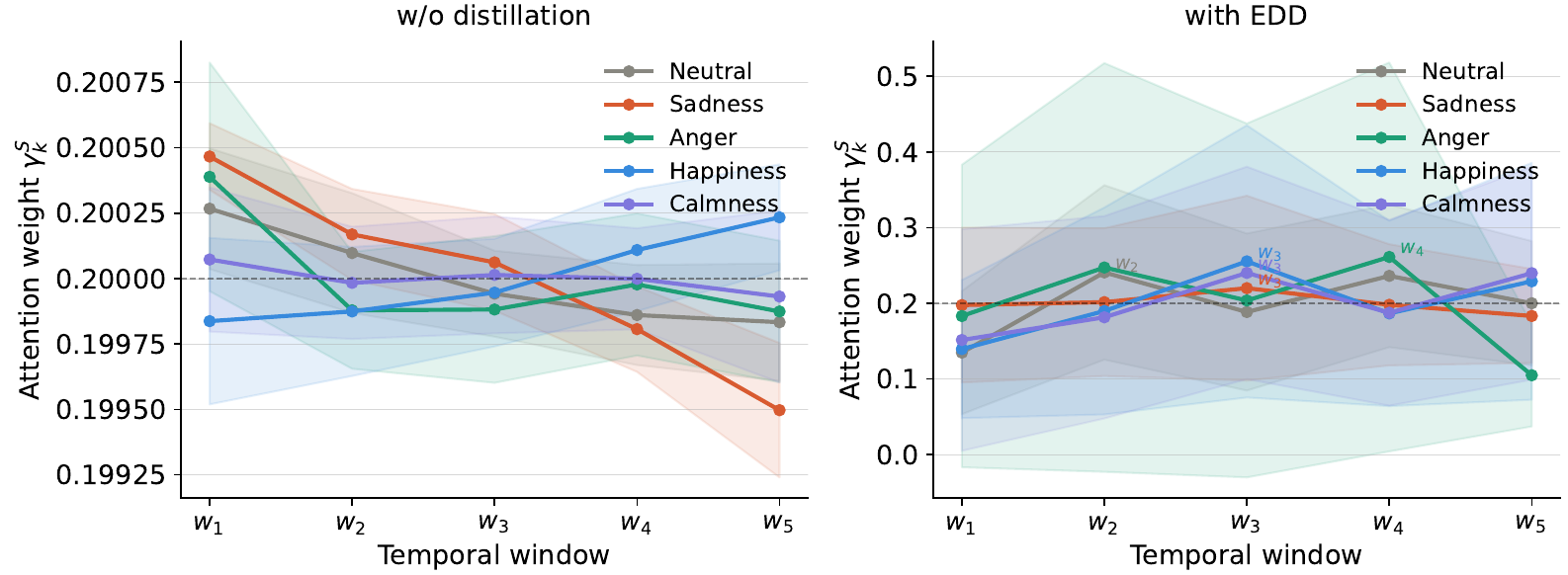}
    \caption{Emotional dynamic weight $\bm{\gamma}^S$ with (right)
    and without (left) EDD. Without distillation,
    all curves cluster near uniform ($1/K=0.2$); with
    distillation, emotion-specific patterns emerge with larger
    variance.}
    
    \label{fig:temporal}
\end{subfigure}
\caption{Interpretability analysis of CDD and EDD.}
\label{fig:interpretability}
\end{figure}

\paragraph{Scalp Topographic Analysis.}
Fig.~\ref{fig:topomap} compares cortical dependency patterns
before and after CDD distillation. Without distillation,
electrode attention is sparse and relatively uniform across
emotions. After distillation, more emotion-specific attention
patterns emerge: neutral shows higher attention over bilateral
occipital electrodes; sadness shows higher attention over the
prefrontal and bilateral temporal--occipital regions; anger
shifts attention toward the prefrontal region; happiness shows higher
attention over the left temporal region; and calmness emphasizes
the right temporal--occipital region. Overall, CDD distillation raises attention weights on emotion-relevant cortical regions, producing more discriminative cortical dependency representations.

\vspace{-8pt}
\paragraph{Emotional Dynamics Analysis.}
Fig.~\ref{fig:temporal} compares the student's emotional
dynamics weights $\bm{\gamma}^S$ before and after EDD
distillation. Without distillation, the weights of all five
emotions remain close to the uniform baseline of 0.2,
indicating that the student assigns equal importance to all
temporal windows. After EDD distillation, the distributions
diverge. Anger starts low at $w_1$, rises through
$w_2$--$w_3$, then drops sharply at $w_5$. Happiness starts low at $w_1$
and peaks at $w_3$. Calmness rises gradually from $w_1$ to
$w_3$ and then maintains a stable level. Neutral and Sadness
remain stable across windows. More importantly, within-category
variance expands substantially after distillation: different
subjects express the same emotion at different moments, and
EDD enables the student to attend to these person-specific
affective peaks.

\section{Conclusion}
We present \textbf{EXIST}, an explicit-guided spatiotemporal
supervision framework for EEG-based emotion recognition in
active emotional expression scenarios. Audio and video carry rich
affective cues but raise privacy concerns at inference.
EXIST addresses this through a two-stream teacher design,
where an audiovisual stream generates affective context that
guides an EEG teacher stream via cross-attention, producing
cortical dependency and emotional dynamics supervision
natively within the EEG space. The
EEG student learns through intra-modal distillation via
CDD and EDD, requiring no cross-modal feature alignment.
CDD supervises inter-electrode cortical dependency to
identify which brain regions are most relevant to emotion,
while EDD supervises emotional dynamics weights to identify
which temporal moments carry the most affective information.
Experiments on EAV and PME4 under a subject-independent
protocol show state-of-the-art performance among EEG-only
methods,and the interpretability
analyses provide insights into the spatial and temporal
decision patterns learned by the model. We hope this work encourages
further exploration of explicit-to-implicit supervision as
a general strategy for privacy-preserving affective
computing.

\section*{AI Use Statement}

In this work, we used generative AI tools solely to assist with
language polishing and improving the clarity and readability of the
manuscript. We did not use generative AI tools for research idea
generation, methodology design, experimental design, data analysis,
code generation, or result interpretation. All AI-assisted text was
carefully reviewed and revised by the authors. We take responsibility
for the final content of this work, including text produced with the
aid of generative AI.

\subsection*{Ethics Statement}

This work uses existing datasets and does not involve the collection
of new human-subject data. All data are used in accordance with their
original research protocols and licenses. Since the task involves EEG,
audio, and visual signals, we recognize potential privacy concerns in
affective computing. Our method requires audiovisual information only
during training and uses EEG alone at inference.

\subsection*{Reproducibility Statement}

We provide detailed descriptions of the model architecture, training
procedure, and distillation objectives in the main paper. Dataset
preprocessing, input representations, temporal window settings, and
baseline implementation details are provided in the appendix.
Additional implementation details, hyperparameter settings, and
cross-subject evaluation protocols are also documented to facilitate
reproduction of the reported results. We will release the source code
and configuration files upon publication.



\bibliography{iclr2027_conference}
\bibliographystyle{iclr2027_conference}

\newpage
\appendix
\section{Appendix}
\renewcommand{\thetable}{A.\arabic{table}}
\setcounter{table}{0}
\renewcommand{\thefigure}{A.\arabic{figure}}
\setcounter{figure}{0}
\section*{Model Architecture Details}
Table~\ref{tab:arch} summarizes the architecture of the
Teacher and Student models. The two share the same EEG
backbone---SGCN followed by ABiLSTM---but differ in their
attention modules: the Teacher injects $\mathbf{c}$ into
both the cortical dependency and emotional dynamics steps
via CDD and EDD, while the Student computes cortical
dependency and emotional dynamics weights from EEG signals
alone. \textcolor{black}{
The reported dimensions correspond to EAV.
For PME4, we use audio-only guidance, with four DE
frequency bands and four emotion classes.
}

\begin{table}[h]
\centering
\small
\setlength{\tabcolsep}{5pt}
\renewcommand{\arraystretch}{1.1}
\caption{Teacher and Student architecture. $^\dagger$
indicates Teacher-only components.}
\label{tab:arch}
\begin{tabular}{llccc}
\toprule
Module & Layer & Input dim & Output dim & Both / Teacher only \\
\midrule
\multirow{3}{*}{AV Encoder$^\dagger$}
  & Audio BiLSTM + Attn Pooling  & 25  & 128 & Teacher only \\
  & Vision BiLSTM + Attn Pooling & 161 & 128 & Teacher only \\
  & Fusion (concat)              & 256 & 256 & Teacher only \\
\midrule
\multirow{4}{*}{SGCN (CDD)}
  & Cortical Dependency ($\mathbf{W}_1$, $\mathbf{W}_2$)
    & 5 & 5 & Both \\
  & AV Cross-Attn ($\mathbf{W}_q$, $\mathbf{W}_k'$)$^\dagger$
    & 256, 5 & 32 & Teacher only \\
  & GCN Layer 1 + LayerNorm      & 5  & 64 & Both \\
  & GCN Layer 2 + LayerNorm      & 64 & 64 & Both \\
\midrule
\multirow{3}{*}{ABiLSTM (EDD)}
  & BiLSTM                       & 1920 & 128 & Both \\
  & Emotional Dynamics (FC + $\mathbf{v}^\top$)
    & 128 & 1 & Both \\
  & AV Cross-Attn ($\mathbf{W}_q$, $\mathbf{W}_k''$)$^\dagger$
    & 256, 128 & 32 & Teacher only \\
\midrule
\multirow{2}{*}{Classifier}
  & Linear + BN + ReLU           & 128 & 64 & Both \\
  & Linear                       & 64  & 5  & Both \\
\bottomrule
\end{tabular}
\end{table}

\subsection*{Pearson Correlation Coefficient (PCC) Prior}
\label{sec:PCC}
For each sample $n$ and window $t$, we compute a $V \times V$ 
PCC matrix over the DE feature vectors of all electrode pairs. 
For electrodes $i$ and $j$:

\begin{equation}
\mathbf{P}_{ij}^{(n,t)} = \frac{\sum_{f=1}^{F}
\left(\mathbf{x}_{i,f}^{(n,t)} - \bar{\mathbf{x}}_i^{(n,t)}\right)
\left(\mathbf{x}_{j,f}^{(n,t)} - \bar{\mathbf{x}}_j^{(n,t)}\right)}
{\sqrt{\sum_{f=1}^{F}\left(\mathbf{x}_{i,f}^{(n,t)} - 
\bar{\mathbf{x}}_i^{(n,t)}\right)^2}
\sqrt{\sum_{f=1}^{F}\left(\mathbf{x}_{j,f}^{(n,t)} - 
\bar{\mathbf{x}}_j^{(n,t)}\right)^2}}
\end{equation}

\textcolor{black}{where $\mathbf{x}_i^{(n,t)} \in \mathbb{R}^{F}$
is the DE feature vector of electrode $i$ at
window $t$, and $\bar{x}_i^{(n,t)}$ denotes its mean.
\textcolor{black}{
Here, $F=5$ for EAV and $F=4$ for PME4.
The frequency bands are delta (1--4 Hz),
theta (4--8 Hz), alpha (8--14 Hz),
beta (14--30 Hz), and gamma (30--45 Hz),
with the gamma band excluded for PME4. }}The resulting matrix 
$\mathbf{P}^{(n,t)} \in [-1, 1]^{V \times V}$ \textcolor{black}{ captures statistical
correlations between electrode-wise DE features} and serves as a 
static spatial prior in the adjacency matrix 
(Eq.~\ref{eq:adjacency}).

\section*{Dataset Details}

\paragraph{EAV.} EAV contains recordings from 42 subjects (aged 
20--30) in a cue-based conversational setting, where subjects 
alternated between listening and speaking phases. Five emotion 
categories are covered: Neutral, Anger, Happiness, Sadness, and 
Calmness. We use Speaking trials only, segmented into 5s windows. 
EEG was recorded with a 30-channel BrainAmp system (Ag/AgCl 
electrodes) at 500\,Hz, downsampled to 100\,Hz, and bandpass 
filtered at 0.5--50\,Hz. Audio and visual features are extracted 
with OpenSMILE (25-dim) and OpenFace (161-dim), respectively. 
We perform three random subject-level splits with 25/8/9 subjects for training, validation, and testing, respectively.

\paragraph{PME4.} PME4 contains recordings from 11 subjects with 
acting experience. Each subject read a fixed neutral sentence while 
expressing one of 7 emotions across 350 trials. We use the 4 
emotions: Anger, Happiness, Sadness, and Fear. 
EEG was recorded at 5\,kHz from 8 scalp electrodes (F3, Fz, F4, 
Cz, P3, Pz, P4, O2), downsampled to 1\,kHz and bandpass filtered 
at 0.1--30\,Hz. Audio features are extracted with OpenSMILE 
(25-dim). We perform three random subject-level splits with 7/2/2 subjects for training, validation, and testing, respectively. \textcolor{black}{
Although PME4 includes facial video recordings,
pre-extracted VGG16 visual features are available
for only three subjects, as the remaining participants
did not consent to sharing their video data.
Therefore, we use audio-only guidance on PME4.} Table~\ref{tab:dataset_appendix} summarizes both datasets.

\begin{table}[t]
\centering
\small
\setlength{\tabcolsep}{5pt}
\renewcommand{\arraystretch}{1.1}
\caption{Summary of datasets.}
\label{tab:dataset_appendix}
\begin{tabular}{lcc}
\toprule
 & EAV & PME4 \\
\midrule
Subjects      & 42                  & 11 \\
Classes       & 5                   & 4 \\
Scenario      & Active dialogue     & Posed expression \\
EEG Device    & BrainAmp            & -- \\
EEG Ch.       & 30                  & 8 \\
SR (Hz)       & 100                 & 1{,}000 \\
Audio         & OpenSMILE (25-dim)  & OpenSMILE (25-dim) \\
Vision        & OpenFace (161-dim)  & -- \\
Train samples & 10{,}000            & 1{,}385 \\
Val samples   & 3{,}200             & 399 \\
Test samples  & 3{,}600             & 399 \\
\bottomrule
\end{tabular}
\end{table}

\begin{table}[t]
\centering
\small
\setlength{\tabcolsep}{5pt}
\renewcommand{\arraystretch}{1.1}

\caption{Input configurations and temporal settings of baseline
methods. Time window indicates whether the input samples are explicitly
constructed using temporal segmentation.}
\label{tab:baseline_details}

\begin{tabular}{lcc}
\toprule
Method & Input Used in Our Experiments & Time Window \\
\midrule

EEGNet
& Raw EEG
& None \\

DGCNN
& DE features
& 1s non-overlapping window \\

EEGFormer
& Raw EEG
& None \\

LaBraM
& Raw EEG
& None \\

iTransformer
& Raw EEG
& None \\

EmT
& rPSD
& 1s non-overlapping window \\

STRFL
& Raw EEG
& 1s non-overlapping window \\

EEG-SCMM
& DE features
& None \\

RGNN
& DE features
& None \\

DMMR
& Raw EEG
& None \\

EXIST
& DE features
& 1s non-overlapping window \\

\bottomrule
\end{tabular}
\end{table}
\subsection{Baseline Implementation Details}

\textcolor{black}{For a fair comparison, in Table~\ref{tab:eeg_only_baseline}, We follow the official implementations of all EEG-only baselines, including their architectures and input representations.
Two models have been adapted and modified according to the tasks. We adapted iTransformer to EEG classification by embedding each channel’s entire time series as a single token, applying self-attention across channels with a learnable channel embedding, and replacing the forecasting projection with a classification head. We initialized LaBraM using the publicly released LaBraM-Base checkpoint, and fine-tuned the model on each training split for 50 epoch.
For methods involving temporal segmentation, we adopt the same 1-second non-overlapping windowing scheme as EXIST to ensure a fair comparison. As summarized in Table~\ref{tab:baseline_details}.}

\textcolor{black}{For all distillation baselines in Table~\ref{tab:main_results_kd}, we used the same EEG student and multimodal teacher architectures as EXIST (GCN, BiLSTM) to ensure fair comparison. Feature-based methods align the student’s attention-pooled BiLSTM representation before the classification head with the corresponding multimodal teacher feature. All other training settings were kept identical to EXIST to ensure a fair comparison.
These settings ensure that our comparison with the baselines is fair.}

\textcolor{black}{For hyperparameter tuning, we kept the model-architectural hyperparameters of each baseline from the official implementations. The learning rate was searched from 1e-3 to 1e-5 on a linear scale, while the batch size was searched over powers of two from 8 to 256. The best configuration was selected based on validation performance, with early stopping applied.}

\subsection{Deployment Setting}
We consider an asymmetric training--deployment setting in which
audiovisual signals are available only as privileged information during
model development. Specifically, synchronized EEG and explicit-modality
signals are collected from a consenting development cohort during
training, whereas deployment users provide EEG only, with no audio or
video required at inference. Thus, EXIST does not eliminate the need
for audiovisual data during training; instead, it transfers knowledge
from these training-only modalities into an EEG-only model for
audiovisual-free deployment.

\begin{figure}[t]
\centering
\includegraphics[width=\textwidth]{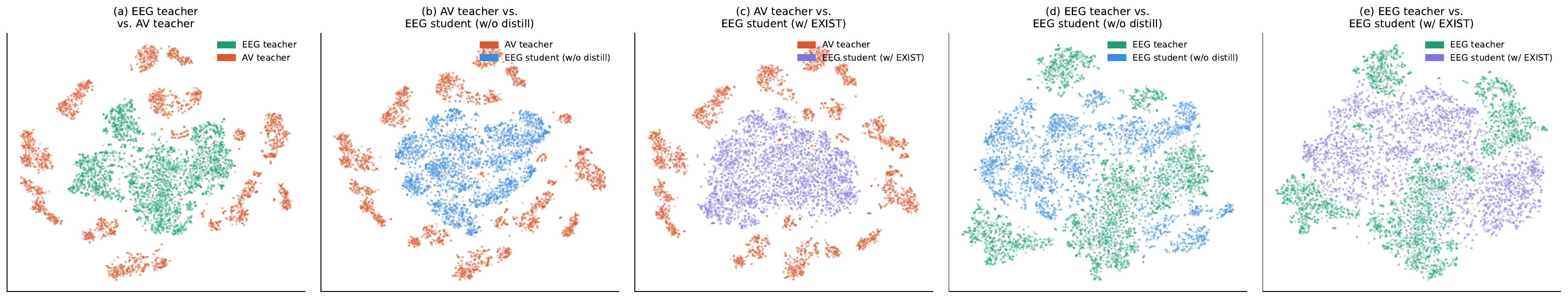}
\caption{t-SNE visualization of feature representations.
\textit{(a)} illustrates a visible separation between EEG and AV
representations, consistent with the modality-gap hypothesis.
\textit{(b)(c)} AV teacher remains separated from both EEG
student variants, showing that EXIST does not force EEG
into the AV space. \textit{(d)(e)} Without distillation,
EEG teacher and student show limited overlap; with EXIST,
their distributions become more overlapping despite no
explicit feature regression, suggesting that CDD and EDD
implicitly align the two EEG representations.}
\label{fig:tsne}
\end{figure}

\section*{More Ablation Studies}

\paragraph{Effect of $\alpha$ Injection.}
Table~\ref{tab:alpha} compares three ways of injecting the
per-electrode resonance score $\alpha$ into the cortical
dependency logits.

{\color{black}
\noindent
Let $\mathbf{L}^{(k)} =
(\mathbf{X}^{(k)}\mathbf{W}_1^\top)
(\mathbf{X}^{(k)}\mathbf{W}_2^\top)^\top$
and
$\mathbf{M}=\mathbf{1}_N\mathbf{1}_N^\top-\mathbf{I}_N$.
The three injection strategies are formulated as follows:
}

{\color{black}
\begin{equation}
\begin{aligned}
\mathbf{S}_{\mathrm{row}}^{T,(k)}
&=
\mathrm{softmax}_{\mathrm{row}}\!\left(
\frac{
\mathbf{L}^{(k)}
+
\operatorname{diag}(\bm{\alpha}^{(k)})\mathbf{M}
}{\tau}
\right),\\[8pt]
\mathbf{S}_{\mathrm{elem}}^{T,(k)}
&=
\mathrm{softmax}_{\mathrm{row}}\!\left(
\frac{
\mathbf{L}^{(k)}
+
\bm{\alpha}^{(k)}
{\bm{\alpha}^{(k)}}^\top
}{\tau}
\right),\\[8pt]
\mathbf{S}_{\mathrm{col}}^{T,(k)}
&=
\mathrm{softmax}_{\mathrm{row}}\!\left(
\frac{
\mathbf{L}^{(k)}
+
\mathbf{1}_N{\bm{\alpha}^{(k)}}^\top
}{\tau}
\right).
\end{aligned}
\label{eq:alpha_injection}
\end{equation}
}

Row-wise injection increases the attention
that AV-salient electrodes pay others, treating them as
active information senders.
Element-wise injection strengthens
connections only between pairs of mutually significant electrodes,
requiring bilateral resonance.
Column-wise injection (EXIST)
increases the attention that all electrodes pay toward
AV-salient electrodes, treating them as important information
receivers.
Column-wise achieves the best result, confirming
that directing information flow toward emotion-relevant
cortical regions is more effective than the alternatives.


\begin{table}[t]
\centering
\small
\setlength{\tabcolsep}{4pt}
\renewcommand{\arraystretch}{1.1}
\caption{Effect of $\alpha$ injection on EAV.}
\label{tab:alpha}
\begin{tabular}{lcc}
\toprule
$\alpha$ injection & Acc (\%) & F1 (\%) \\
\midrule
Row-wise
& 40.78\std{1.68}
& 39.93\std{1.50} \\
Element-wise
& 40.83\std{2.44}
& 39.62\std{2.51} \\
Column-wise (Ours)
& \textbf{41.49}\std{2.33}
& \textbf{40.04}\std{1.42} \\
\bottomrule
\end{tabular}
\end{table}


\paragraph{\textcolor{black}{Effect of Spatial Prior Construction.}}
{\color{black}
In EXIST, the PCC-based prior is used to construct statistical
correlations between EEG electrodes.
Specifically, DE-based PCC measures the similarity of spectral
feature patterns across electrodes, providing an initial graph
structure to guide feature aggregation in the subsequent GCN.
We apply ReLU to obtain a non-negative adjacency matrix
compatible with standard degree-normalized graph convolution.

Our choice of DE PCC (ReLU) was based on empirical comparisons
of several spatial prior construction methods, including PCC
from raw EEG and DE features with absolute-value or ReLU
transformations, as well as PLV.
As shown in Table~\ref{tab:pcc_comparison},
DE PCC (ReLU) achieved the best overall performance among
these alternatives, supporting our choice.
All evaluated priors improve performance over the model
without a spatial prior, supporting the effectiveness of
introducing an initial static prior to model
inter-electrode relationships.
}


\begin{table}[t]
\centering
\small
\setlength{\tabcolsep}{5pt}
\renewcommand{\arraystretch}{1.1}

\caption{\textcolor{black}{
Comparison of spatial prior construction methods on EAV.}}
\label{tab:pcc_comparison}

{\color{black}

\begin{tabular}{lcc}
\toprule
Spatial Prior
& Accuracy (\%) $\uparrow$
& F1 (\%) $\uparrow$ \\
\midrule

No spatial prior
& $40.77 \pm 2.08$
& $38.82 \pm 2.06$ \\

Raw EEG PCC (Abs)
& $41.41 \pm 3.01$
& $40.01 \pm 2.83$ \\

Raw EEG PCC (ReLU)
& $41.11 \pm 2.32$
& $40.04 \pm 2.46$ \\

DE PCC (Abs)
& $41.37 \pm 2.82$
& $39.75 \pm 2.66$ \\

PLV
& $41.13 \pm 2.59$
& $39.78 \pm 2.66$ \\

DE PCC (ReLU) (Ours)
& $\mathbf{41.49 \pm 2.33}$
& $\mathbf{40.04 \pm 1.42}$ \\

\bottomrule
\end{tabular}
}

\arrayrulecolor{black}
\end{table}

\paragraph{Feature Space Analysis.}
Fig.~\ref{fig:tsne} visualizes t-SNE projections of
representations from the AV teacher, EEG teacher, and EEG
student. Fig.~(a) confirms that EEG and AV representations
occupy fundamentally different feature spaces, explaining
why direct cross-modal feature alignment induces negative
transfer. Figs.~(b) and~(c) show that the AV teacher
remains separated from both EEG student variants, confirming
that EXIST does not force EEG representations into the AV
space, consistent with its design of treating audiovisual
context as a reference signal rather than a regression
target. Comparing Figs.~(d) and~(e), without distillation
the EEG teacher and student distributions show limited
overlap; after EXIST distillation, their distributions
exhibit greater overlap despite no explicit feature-level
regression, suggesting that CDD and EDD implicitly encourage
the student to develop cortical dependency and emotional
dynamics representations more consistent with the AV-guided
EEG teacher.

\begin{wraptable}{r}{0.45\columnwidth}
\vspace{-10pt}
\centering
\small
\setlength{\tabcolsep}{5pt}
\renewcommand{\arraystretch}{1.1}
\caption{Effect of AV guidance on EEG teacher on EAV.}
\label{tab:teacher_guidance}
\begin{tabular}{lcc}
\toprule
EEG Teacher Config & Acc (\%) & F1 (\%) \\
\midrule
w/o guidance       & 38.72\std{2.58} & 38.04\std{2.55} \\
w/o spatial        & 45.04\std{1.96} & 43.61\std{2.81} \\
w/o temporal       & 46.06\std{1.27} & 45.37\std{1.50} \\
w/ boths    & \textbf{50.33}\std{2.65} & \textbf{48.91}\std{4.27} \\
\bottomrule
\end{tabular}
\vspace{-8pt}
\end{wraptable}

\paragraph{Effect of AV Guidance on EEG Teacher.}
Table~\ref{tab:teacher_guidance} ablates the contribution
of spatial and temporal AV guidance to the EEG teacher.
Without any guidance, the teacher reduces to a standard
EEG-only model at 38.72\%. Removing spatial guidance
(temporal only) raises accuracy to 45.04\%, and removing
temporal guidance (spatial only) reaches 46.06\%---both
substantially above the no-guidance baseline, confirming
that each component independently contributes to the
teacher's performance. Combining both achieves 50.33\%,
with spatial and temporal guidance providing complementary
gains. These results confirm that AV-guided cortical dependency
and emotional dynamics supervision substantially improves
the EEG teacher, which in turn provides richer distillation
targets for the student.

\begin{table}[h]
\centering
\small
\setlength{\tabcolsep}{5pt}
\renewcommand{\arraystretch}{1.1}
\caption{Effect of temporal window size on EAV. $T$ denotes
the number of windows per trial.}
\label{tab:window_size}
\begin{tabular}{ccrcccc}
\toprule
\multirow{2}{*}{Window (s)} &
\multirow{2}{*}{$T$} &
\multicolumn{2}{c}{EEG Student} &
\multicolumn{2}{c}{EEG Teacher} \\
\cmidrule(lr){3-4} \cmidrule(lr){5-6}
& & Acc (\%) & F1 (\%) & Acc (\%) & F1 (\%) \\
\midrule
0.1 & 50 & 38.67\std{1.32} & 36.12\std{1.41} & 43.90\std{5.12} & 40.42\std{7.53} \\
0.5 & 10 & 40.50\std{2.18} & 39.85\std{2.31} & 46.04\std{4.02} & 44.00\std{5.11} \\
1.0 &  5 & \textbf{41.49}\std{2.33} & \textbf{40.04}\std{1.42} & \textbf{50.33}\std{2.65} & \textbf{48.91}\std{4.27} \\
2.5 &  2 & 39.60\std{2.30} & 37.92\std{2.45} & 44.93\std{2.53} & 44.42\std{2.70} \\
\bottomrule
\end{tabular}
\end{table}

\paragraph{Effect of Temporal Window Size.}
Table~\ref{tab:window_size} reports the effect of temporal
window size on both the EEG student and teacher on EAV.
With a 0.1s window, the student achieves 38.67\% accuracy
and the teacher 43.90\%, indicating that overly short
segments may provide insufficient spectral information for
stable EEG representation learning. Increasing the window
size to 0.5s improves both models, with the student reaching
40.50\% and the teacher 46.04\%. The 1.0s window achieves
the best overall performance, yielding 41.49\% accuracy for
the student and 50.33\% for the teacher, suggesting a good
balance between spectral representation quality and temporal
granularity. When the window size increases to 2.5s,
performance decreases to 39.60\% and 44.93\%, respectively.
With only two temporal windows per trial, the reduced temporal
resolution limits the ability of EDD to distinguish
emotionally informative moments. Overall, these results
suggest that a 1.0s window provides the most suitable
temporal resolution for EXIST on EAV.

\begin{figure}[t]
\centering
\includegraphics[width=\textwidth]{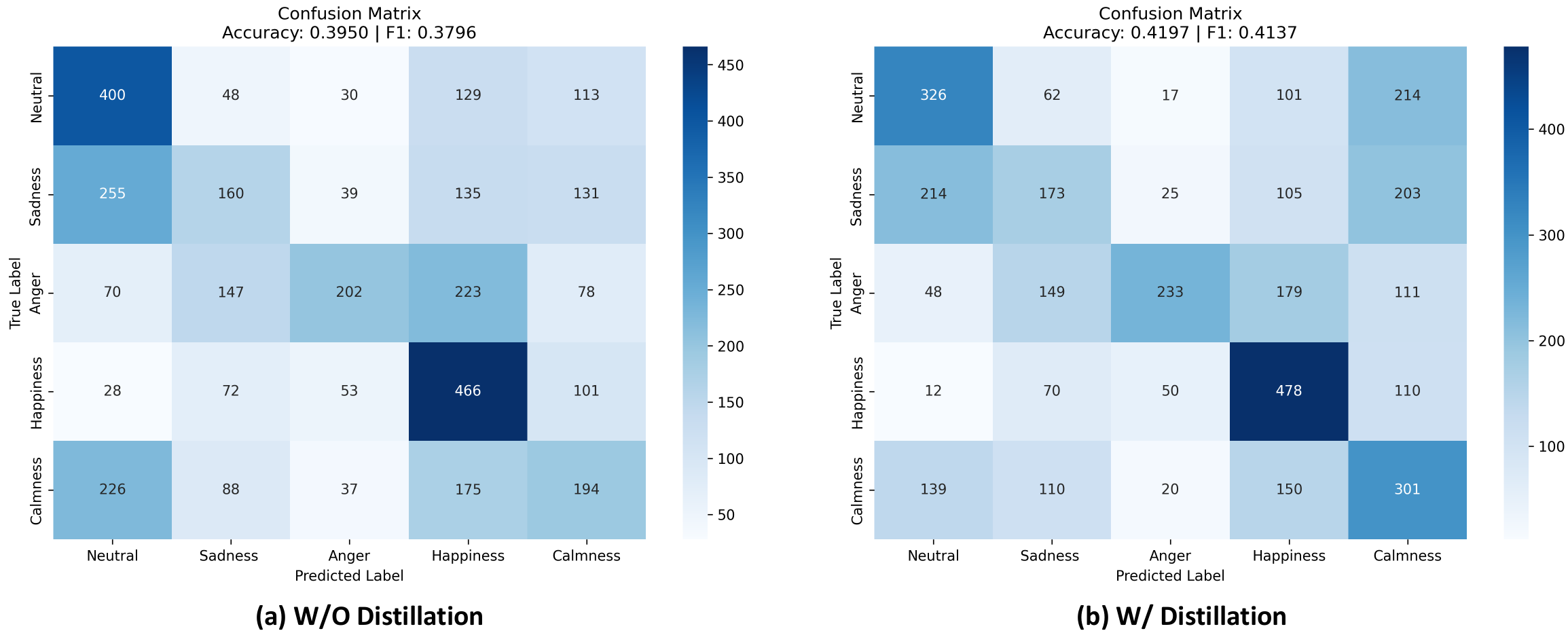}
\caption{Confusion matrices of the EEG student without (a)
and with (b) EXIST distillation on EAV. Numbers indicate
the count of test samples per cell.}
\label{fig:confusion_matrix}
\end{figure}
\paragraph{Per-class Analysis via Confusion Matrices}

Fig.~\ref{fig:confusion_matrix} compares the per-class recognition
patterns of the EEG student before and after EXIST
distillation on one cross-subject split of the EAV dataset. Without distillation, Happiness is the
best-recognised class (466/720, 64.7\%), while Sadness
is the most confused, with 255 samples misclassified as
Neutral. After distillation, several consistent improvements emerge.
Anger recognition improves from 202 to 233 correct
predictions, and Calmness improves substantially from 194
to 301, suggesting that EXIST helps the student develop
more discriminative representations for these two
categories. Happiness remains the strongest class (478). Sadness remains the most challenging
category, with 214 samples still confused as Neutral,
consistent with the known difficulty of separating negative
low-arousal states in cross-subject EEG. Overall, distillation produces more balanced
recognition across categories.


\paragraph{\textcolor{black}{
Trade-off Between Global and Window-Aligned AV Guidance.}}
{\color{black}
EDD uses a globally shared AV context to estimate the
relative importance of EEG windows with respect to the
trial-level emotional state, without assuming precise
temporal alignment between EEG and AV signals.
To examine this design choice, we compare globally shared
and window-aligned AV guidance on EAV.
As shown in Table~\ref{tab:temporal_alignment},
window-aligned guidance achieves slightly higher accuracy
(+0.22 percentage points) and weighted F1 (+0.54 points).
This suggests that temporally aligned AV features can
provide useful fine-grained guidance when EEG and AV
recordings are sufficiently synchronized.
Nevertheless, we retain the globally shared context
because it is consistent with trial-level emotion
supervision and does not require precise window-level
correspondence, which may be affected by variable
cross-modal response delays.
}


\begin{table}[t]
\centering
\small
\setlength{\tabcolsep}{5pt}
\renewcommand{\arraystretch}{1.1}

\caption{\textcolor{black}{
Comparison of globally shared and window-aligned
AV guidance on EAV.}}
\label{tab:temporal_alignment}

{
\color{black}

\begin{tabular}{lcc}
\toprule
AV Guidance
& Acc. (\%) $\uparrow$
& F1 (\%) $\uparrow$ \\
\midrule

Globally shared AV context
& $41.49 \pm 2.33$
& $40.04 \pm 1.42$ \\

Window-aligned AV context
& $\mathbf{41.71 \pm 2.49}$
& $\mathbf{40.58 \pm 2.41}$ \\

\bottomrule
\end{tabular}
}

\arrayrulecolor{black}
\end{table}

\begin{table}[t]
\centering
\caption{Ablation study on the source of teacher supervision. 
The EEG-only self-distillation variant removes AV information while keeping the 
distillation objectives unchanged.}
\label{tab:teacher_source}
\setlength{\tabcolsep}{6pt}
\begin{tabular}{lccc}
\toprule
Method & Teacher Input & Acc (\%) & F1 (\%) \\
\midrule
No distillation & -- & 38.72\std{2.58} & 38.04\std{2.55} \\
EEG self-distillation & EEG & 38.39\std{3.02} & 38.01\std{2.93} \\
EXIST & EEG+AV & 41.49\std{2.33} & 40.04\std{1.42} \\
\bottomrule
\end{tabular}
\end{table}

\paragraph{Analysis of the Source of Improvement}
To analyze whether the improvement of EXIST comes from the regularization effect 
of the distillation objectives or the privileged audiovisual (AV) knowledge 
provided by the teacher, we conduct an additional ablation experiment. 
Specifically, we remove the AV modality from the teacher while keeping the 
proposed CDD and EDD objectives unchanged, resulting in an EEG-only 
self-distillation variant. In this setting, the teacher generates supervision 
using only EEG representations without accessing privileged AV information. As shown in Table~\ref{tab:teacher_source}, the EEG-only self-distillation 
variant achieves $38.39\%$ Acc and $38.01\%$ F1 on EAV, which is comparable to 
the student without distillation ($38.72\%$ Acc and $38.04\%$ F1), but lower 
than EXIST ($41.49\%$ Acc and $40.04\%$ F1). This result indicates that the 
distillation objectives alone provide limited improvement when no additional 
modal information is available. The performance gain of EXIST comes mainly 
from the privileged AV guidance, which transfers complementary emotional 
information from the multimodal teacher to the only student with EEG.

\paragraph{Effect of EEG Backbone Scale.}
We first investigate the effect of EEG backbone capacity on the distilled 
student performance. As shown in Table~\ref{tab:backbone_scale}, increasing the 
GCN/LSTM dimensions from $64/128$ to $128/256$ increases the parameter count 
from $1.05$M to $8.71$M, but does not lead to further performance improvement. 
The smaller backbone achieves $41.49\%$ Acc and $40.04\%$ F1, while the larger 
backbone obtains $41.25\%$ Acc and $38.43\%$ F1. This result suggests that the 
performance gain of EXIST does not mainly come from increasing student model 
capacity, but from the proposed knowledge transfer mechanism. The performance drop of the larger model may result from overfitting due to the limited dataset size.

\begin{table}[t]
\centering
\caption{Effect of EEG backbone parameter scale on distilled student performance.}
\label{tab:backbone_scale}
\setlength{\tabcolsep}{8pt}
\begin{tabular}{lccc}
\toprule
GCN/LSTM Dims & Params & Acc (\%) & F1 (\%) \\
\midrule
64/128 & 1.05M & 41.49\std{2.33} & 40.04\std{1.42} \\
128/256 & 8.71M & 41.25\std{1.90} & 38.43\std{2.48} \\
\bottomrule
\end{tabular}
\end{table}

\paragraph{Analysis of Teacher--Student Knowledge Alignment.}
To further analyze the knowledge transfer process, we measure the KL 
divergence between the EEG teacher and student representations before and 
after distillation on the EAV test set. As shown in 
Table~\ref{tab:knowledge_alignment}, applying CDD reduces the cortical-dependency KL 
divergence from $3.17$ to $1.16$, while applying EDD reduces the 
emotional-dynamics KL divergence from $1.18$ to $0.14$. These results indicate that CDD and EDD effectively reduce the discrepancy 
between teacher and student with respect to their corresponding spatial and 
temporal supervision targets. The remaining cortical-dependency 
KL divergence also indicates that knowledge transfer is effective but 
incomplete, which may partially explain the performance gap between the 
AV-guided teacher and the EEG-only student. AV can reveal substantially richer affective structure in EEG space, but directly distilling this privileged knowledge is difficult. EXIST converts this information into EEG-native spatial and temporal supervision.
\begin{table}[t]
\centering
\small
\setlength{\tabcolsep}{5pt}
\renewcommand{\arraystretch}{1.15}

\caption{Analysis of teacher--student knowledge alignment.
CDD and EDD improve the alignment of cortical dependency and emotional
dynamics, respectively.}
\label{tab:knowledge_alignment}

\begin{tabular}{lcccc}
\toprule
Method
& Cortical KL $\downarrow$
& Emotional KL $\downarrow$
& Acc (\%)
& F1 (\%) \\
\midrule

Student w/o KD
& 3.17
& 1.18
& 38.72
& 38.04 \\

EXIST
& \textbf{1.16}
& \textbf{0.14}
& \textbf{41.49}
& \textbf{40.04} \\

\bottomrule
\end{tabular}
\end{table}

\begin{table}[!t]
\centering
\setlength{\tabcolsep}{5pt}
\renewcommand{\arraystretch}{1.1}

\caption{Cross-backbone evaluation on EEGFormer.}
\label{tab:cross_backbone}

\begin{tabular}{lccccc}
\toprule
Backbone & Distillation 
& EAV Acc (\%) & EAV F1 (\%)
& PME4 Acc (\%) & PME4 F1 (\%)\\
\midrule

EEGFormer
& None
& $38.08$\std{0.48}
& $35.58$\std{0.82}
& $25.15$\std{0.15}
& $16.90$\std{1.70} \\

EEGFormer
& EXIST (CDD+EDD)
& \textbf{$39.45$}\std{0.41}
& \textbf{$38.28$}\std{0.37}
& \textbf{$27.68$}\std{0.53}
& \textbf{$26.18$}\std{0.20} \\

\bottomrule
\end{tabular}
\end{table}
\paragraph{Cross-backbone Transferability Analysis}
To investigate whether EXIST is tied to a specific EEG backbone, we
further evaluate the proposed CDD and EDD objectives on EEGFormer
\citep{wan2023eegformer}, a Transformer-based EEG emotion recognition
model with an architecture different from our default GCN--LSTM
student. EEGFormer consists of two key components: a Synchronous Transformer
that captures inter-electrode dependencies through spatial attention,
and a Temporal Transformer that models temporal interactions among EEG
tokens. Therefore, its intermediate representations naturally align
with the two types of knowledge transferred by EXIST: CDD targets
spatial dependency patterns among EEG electrodes, while EDD targets
temporal importance distributions. For this experiment, we replace only the EEG student backbone with EEGFormer while keeping the teacher network, distillation objectives, and optimization protocol unchanged. As shown in Table~\ref{tab:cross_backbone}, EXIST consistently improves
EEGFormer on both datasets. These results demonstrate that EXIST is not restricted to the original GCN--LSTM backbone. Instead, CDD and EDD can be instantiated on
different EEG architectures as long as the backbone provides
spatial and temporal intermediate representations.


\paragraph{\textcolor{black}{Effect of Additional Distillation Strategies.}}
{\color{black}
To investigate whether additional knowledge distillation
can further improve EEG student performance, we combine
CDD and EDD with conventional feature- and logits-level
distillation.
As shown in Table~\ref{tab:additional_kd}, adding feature
or logits distillation does not improve performance over
CDD+EDD alone.
Specifically, feature distillation reduces accuracy
from 41.49\% to 40.79\%, while logits distillation
achieves 41.24\%.
Combining both strategies further decreases accuracy
to 40.97\%.
Similar trends are observed in weighted F1.
These results suggest that directly matching teacher
features or predictions provides limited additional
benefit beyond the spatial and temporal supervision
transferred by CDD and EDD.
}


\begin{table}[t]
\centering
\small
\setlength{\tabcolsep}{5pt}
\renewcommand{\arraystretch}{1.1}

\caption{\textcolor{black}{
Effect of additional distillation strategies on EAV.
Feature- and logits-level distillation are added
to the existing CDD+EDD framework.}}
\label{tab:additional_kd}

{
\color{black}

\begin{tabular}{lcc}
\toprule
Method
& Accuracy (\%) $\uparrow$
& F1 (\%) $\uparrow$ \\
\midrule

CDD+EDD (EXIST)
& $\mathbf{41.49 \pm 2.33}$
& $\mathbf{40.04 \pm 1.42}$ \\

+ Feature distillation
& $40.79 \pm 2.14$
& $39.38 \pm 1.75$ \\

+ Logits distillation
& $41.24 \pm 2.21$
& $39.95 \pm 1.82$ \\

+ Feature + Logits distillation
& $40.97 \pm 1.78$
& $39.34 \pm 2.20$ \\

\bottomrule
\end{tabular}
}

\arrayrulecolor{black}
\end{table}


\paragraph{\textcolor{black}{Effect of Audiovisual Guidance.}}
{\color{black}
To examine whether the improvements arise from meaningful
cross-modal supervision and assess the robustness of EXIST
to imperfect AV guidance, we conduct experiments with
mismatched, noisy, and missing AV inputs during training.
Specifically, we consider within-class, different-class,
and fully shuffled AV guidance, Gaussian noise at two
intensity levels, and 50\% randomly missing AV guidance.
For noisy guidance, Gaussian noise scaled by the
training-set feature standard deviation is added to
the AV features.
For missing guidance, audio or video features are
randomly zero-masked with a 50\% probability for each
training sample.

\textbf{(1) Effectiveness of AV Guidance.}
As shown in Table~\ref{tab:av_guidance_robustness},
the results provide several observations:

\textbf{(a) vs. (b):}
Paired AV guidance improves accuracy by 2.77 percentage
points over the no-guidance baseline, indicating that
AV-guided supervision provides useful information
for EEG emotion recognition.

\textbf{(a) vs. (c):}
Within-class shuffling reduces accuracy by 2.06 points,
indicating that correct sample-level EEG--AV correspondence
matters beyond shared emotion labels.

\textbf{(c) vs. (d):}
Within-class shuffled guidance outperforms
different-class shuffled guidance by 1.20 points,
suggesting that emotion-class consistency contributes
to effective cross-modal supervision.

\textbf{(c) vs. (e):}
Within-class shuffled guidance achieves 1.08 points
higher accuracy than fully shuffled guidance,
further supporting the usefulness of
emotion-class-consistent AV information.

\textbf{(b) vs. (e):}
Fully shuffled guidance performs slightly worse
than no AV guidance, suggesting that mismatched
AV information may introduce misleading supervision.

Together, these results suggest that the improvements
depend on correctly paired EEG--AV information,
rather than merely additional training signals
or regularization.

\textbf{(2) Robustness to Noisy and Missing AV Guidance.}
We further evaluate the effect of noisy and incomplete
AV inputs during training.

\textbf{(a) vs. (f)/(g):}
Adding Gaussian noise reduces accuracy from 41.49\%
to 39.90\% and 39.51\% at noise intensities
$\alpha=0.3$ and $\alpha=0.5$, respectively.
Both settings remain above the no-guidance baseline
by 1.18 and 0.79 percentage points.

\textbf{(a) vs. (h):}
With 50\% missing AV guidance, accuracy decreases
to 39.54\%, but remains 0.82 percentage points
above the no-guidance baseline.

These results show that noisy or partially missing
AV inputs can still provide useful supervision,
although imperfect guidance reduces performance.
}


\paragraph{\textcolor{black}{
Interpretability of Learned Spatial and Temporal Attention.}}
{\color{black}
To examine whether the spatial and temporal attention
patterns learned by EXIST contribute to emotion recognition,
we conduct electrode- and temporal-window perturbation
experiments on EAV.
Specifically, we compare the performance degradation caused
by masking high-attention and low-attention regions.
The selected electrodes or temporal windows are masked
by setting their normalized DE features to zero.
High-attention electrodes are identified using the
column-averaged CDD attention scores, while high-attention
windows are selected according to the EDD temporal
attention weights.

\textbf{Spatial attention.}
As shown in Table~\ref{tab:electrode_perturbation},
masking high-attention electrodes consistently causes
larger performance degradation than masking
low-attention electrodes.
At a 30\% masking ratio, accuracy decreases by
7.43 percentage points when masking high-attention
electrodes, compared with only 1.67 points when
masking low-attention electrodes.
This suggests that the spatial dependencies learned
through CDD identify electrodes that contribute
more strongly to emotion recognition.

\textbf{Temporal attention.}
Table~\ref{tab:temporal_perturbation} reports the
results of masking temporal windows selected
according to EDD attention weights.
Masking the two highest-attention windows reduces
accuracy by 3.80 percentage points, compared with
1.94 points for the two lowest-attention windows.
A similar trend is observed for weighted F1,
with reductions of 3.60 and 2.22 points, respectively.
These results indicate that EDD assigns higher
attention weights to EEG windows that have a greater
impact on emotion recognition.

Together, these perturbation experiments provide
quantitative evidence that the spatial and temporal
attention patterns learned by EXIST are associated
with classification performance, complementing
the qualitative visualizations in Fig.~5.
}


\begin{table*}[t]
\centering
\small
\setlength{\tabcolsep}{6pt}
\renewcommand{\arraystretch}{1.1}

\caption{\textcolor{black}{
Electrode perturbation analysis on EAV.
High- and low-attention electrodes are selected
according to column-averaged CDD attention scores.
Performance is evaluated after masking the
corresponding normalized DE features.}}
\label{tab:electrode_perturbation}

{
\color{black}

\begin{tabular*}{\textwidth}{
@{\extracolsep{\fill}}cccccc}
\toprule
\multirow{2}{*}{Mask Ratio}
& \multirow{2}{*}{Masked Electrodes}
& \multicolumn{2}{c}{High-Attention Masking}
& \multicolumn{2}{c}{Low-Attention Masking} \\
\cmidrule(lr){3-4}
\cmidrule(lr){5-6}
& & Acc. (\%) & F1 (\%)
& Acc. (\%) & F1 (\%) \\
\midrule

0\% & 0
& $41.49 \pm 2.33$
& $40.04 \pm 1.42$
& $41.49 \pm 2.33$
& $40.04 \pm 1.42$ \\

10\% & 3
& $37.68 \pm 2.61$
& $36.46 \pm 1.93$
& $41.44 \pm 2.40$
& $40.24 \pm 1.44$ \\

20\% & 6
& $35.09 \pm 2.11$
& $33.92 \pm 1.53$
& $40.50 \pm 1.86$
& $39.41 \pm 0.89$ \\

30\% & 9
& $34.06 \pm 2.03$
& $33.02 \pm 1.62$
& $39.82 \pm 1.89$
& $38.72 \pm 1.09$ \\

\bottomrule
\end{tabular*}
}

\arrayrulecolor{black}
\end{table*}


\begin{table*}[t]
\centering
\small
\setlength{\tabcolsep}{6pt}
\renewcommand{\arraystretch}{1.1}

\caption{\textcolor{black}{
Temporal-window perturbation analysis on EAV.
High- and low-attention windows are selected
according to EDD temporal attention weights.
Performance is evaluated after masking the
corresponding normalized DE features.}}
\label{tab:temporal_perturbation}

{
\color{black}

\begin{tabular*}{\textwidth}{
@{\extracolsep{\fill}}ccccc}
\toprule
\multirow{2}{*}{Masked Windows}
& \multicolumn{2}{c}{High-Attention Masking}
& \multicolumn{2}{c}{Low-Attention Masking} \\
\cmidrule(lr){2-3}
\cmidrule(lr){4-5}
& Acc. (\%) & F1 (\%)
& Acc. (\%) & F1 (\%) \\
\midrule

0
& $41.49 \pm 2.33$
& $40.04 \pm 1.42$
& $41.49 \pm 2.33$
& $40.04 \pm 1.42$ \\

1
& $40.47 \pm 2.77$
& $39.35 \pm 2.23$
& $41.01 \pm 1.93$
& $39.44 \pm 0.99$ \\

2
& $37.69 \pm 2.77$
& $36.44 \pm 2.77$
& $39.55 \pm 2.40$
& $37.82 \pm 1.28$ \\

\bottomrule
\end{tabular*}
}

\arrayrulecolor{black}
\end{table*}


\begin{table}[t]
\centering
\small
\setlength{\tabcolsep}{5pt}
\renewcommand{\arraystretch}{1.1}

\caption{\textcolor{black}{
Effect of mismatched, noisy, and missing AV guidance
on EAV. All AV perturbations are applied during training.}}
\label{tab:av_guidance_robustness}

{
\color{black}

\begin{tabular}{clcc}
\toprule
No. & AV Guidance
& Acc. (\%)
& F1 (\%) \\
\midrule

(a) & Paired AV guidance
& $\mathbf{41.49 \pm 2.33}$
& $\mathbf{40.04 \pm 1.42}$ \\

(b) & Without AV guidance
& $38.72 \pm 2.58$
& $38.04 \pm 2.55$ \\

(c) & Within-class shuffled
& $39.43 \pm 2.45$
& $38.32 \pm 2.49$ \\

(d) & Different-class shuffled
& $38.23 \pm 2.52$
& $37.42 \pm 1.97$ \\

(e) & Fully shuffled
& $38.35 \pm 2.65$
& $37.81 \pm 2.33$ \\

(f) & Gaussian noise ($\alpha=0.3$)
& $39.90 \pm 2.49$
& $38.73 \pm 2.35$ \\

(g) & Gaussian noise ($\alpha=0.5$)
& $39.51 \pm 2.51$
& $38.31 \pm 2.62$ \\

(h) & 50\% missing AV guidance
& $39.54 \pm 3.04$
& $37.82 \pm 2.93$ \\

\bottomrule
\end{tabular}
}

\arrayrulecolor{black}
\end{table}


\begingroup
\color{black}

\subsection{Subject-Level Statistical Analysis}
\label{app:subject_level}

To further evaluate the statistical reliability of EXIST,
we conduct subject-level comparisons on EAV and PME4.
We report accuracy and weighted F1 for each subject--split
pair and perform two-sided paired t-tests on the
corresponding performance differences.


\paragraph{Complementarity of CDD and EDD.}

Table~\ref{tab:subject_cdd_edd} compares CDD+EDD
with CDD-Only on EAV.
Across 27 subject--split pairs, adding EDD improves
accuracy in 20/27 cases and weighted F1 in 20/27 cases.
Paired t-tests show statistically significant improvements
in accuracy ($p=0.0437$) and weighted F1 ($p=0.0135$).
These results provide further evidence of the contribution
of EDD, despite its relatively small average improvement
over CDD-Only.

\begin{table*}[t]
\centering
\color{black}
 
\scriptsize
\setlength{\tabcolsep}{5pt}
\renewcommand{\arraystretch}{1.05}

\caption{Subject-level comparison between CDD+EDD
and CDD-Only on EAV.
$\Delta$ denotes the performance difference
(CDD+EDD minus CDD-Only).
$p$-values are obtained using two-sided paired t-tests
across 27 subject--split pairs.}
\label{tab:subject_cdd_edd}

\begin{tabular*}{\textwidth}{@{\extracolsep{\fill}}c c c c c c c c}
\toprule
Split & Subject
& CDD+EDD Acc. (\%)
& CDD Acc. (\%)
& $\Delta$ Acc. (pp)
& CDD+EDD F1 (\%)
& CDD F1 (\%)
& $\Delta$ F1 (pp) \\
\midrule

1 & S07 & 43.00 & 42.25 & \textbf{+0.75}
& 38.03 & 35.19 & \textbf{+2.84} \\

1 & S08 & 40.75 & 40.00 & \textbf{+0.75}
& 35.54 & 34.13 & \textbf{+1.41} \\

1 & S10 & 38.25 & 41.00 & $-2.75$
& 29.54 & 29.73 & $-0.19$ \\

1 & S13 & 36.25 & 36.00 & \textbf{+0.25}
& 27.11 & 28.37 & $-1.26$ \\

1 & S20 & 62.75 & 63.50 & $-0.75$
& 59.02 & 54.97 & \textbf{+4.05} \\

1 & S22 & 40.25 & 41.00 & $-0.75$
& 31.61 & 30.89 & \textbf{+0.72} \\

1 & S24 & 55.75 & 57.00 & $-1.25$
& 53.31 & 48.56 & \textbf{+4.75} \\

1 & S28 & 59.25 & 58.75 & \textbf{+0.50}
& 55.92 & 50.10 & \textbf{+5.82} \\

1 & S29 & 25.50 & 25.25 & \textbf{+0.25}
& 15.50 & 17.89 & $-2.39$ \\

\midrule

2 & S01 & 40.25 & 38.50 & \textbf{+1.75}
& 35.37 & 33.26 & \textbf{+2.11} \\

2 & S04 & 54.25 & 53.00 & \textbf{+1.25}
& 49.94 & 47.59 & \textbf{+2.35} \\

2 & S14 & 27.25 & 26.25 & \textbf{+1.00}
& 23.06 & 21.69 & \textbf{+1.37} \\

2 & S23 & 33.50 & 32.25 & \textbf{+1.25}
& 30.39 & 26.90 & \textbf{+3.49} \\

2 & S24 & 60.25 & 57.00 & \textbf{+3.25}
& 59.42 & 53.71 & \textbf{+5.71} \\

2 & S30 & 28.25 & 27.50 & \textbf{+0.75}
& 21.89 & 20.76 & \textbf{+1.13} \\

2 & S32 & 44.50 & 43.75 & \textbf{+0.75}
& 38.01 & 39.05 & $-1.04$ \\

2 & S35 & 33.00 & 31.75 & \textbf{+1.25}
& 32.95 & 29.60 & \textbf{+3.35} \\

2 & S37 & 30.25 & 28.50 & \textbf{+1.75}
& 27.25 & 26.82 & \textbf{+0.43} \\

\midrule

3 & S02 & 31.50 & 30.50 & \textbf{+1.00}
& 23.88 & 23.32 & \textbf{+0.56} \\

3 & S12 & 33.00 & 33.75 & $-0.75$
& 28.68 & 31.02 & $-2.34$ \\

3 & S14 & 32.50 & 31.75 & \textbf{+0.75}
& 23.42 & 26.53 & $-3.11$ \\

3 & S15 & 36.50 & 37.00 & $-0.50$
& 32.59 & 32.18 & \textbf{+0.41} \\

3 & S20 & 69.25 & 69.00 & \textbf{+0.25}
& 68.15 & 64.03 & \textbf{+4.12} \\

3 & S23 & 37.00 & 36.00 & \textbf{+1.00}
& 26.88 & 26.22 & \textbf{+0.66} \\

3 & S24 & 58.00 & 57.50 & \textbf{+0.50}
& 56.65 & 55.79 & \textbf{+0.86} \\

3 & S31 & 32.25 & 32.50 & $-0.25$
& 25.02 & 27.24 & $-2.22$ \\

3 & S39 & 37.00 & 36.50 & \textbf{+0.50}
& 33.34 & 33.03 & \textbf{+0.31} \\

\midrule

\multicolumn{2}{c}{\textbf{Paired t-test}}
& -- & --
& \textbf{$p=0.0437$}
& -- & --
& \textbf{$p=0.0135$} \\

\bottomrule
\end{tabular*}
\end{table*}


\paragraph{Comparison with DGCNN on EAV.}

Table~\ref{tab:subject_dgcnn} presents the subject-level
comparison between EXIST and DGCNN on EAV.
Across 27 subject--split evaluations, EXIST outperforms
DGCNN in 19 cases for accuracy and 18 cases for
weighted F1.
Two-sided paired t-tests show statistically significant
improvements in accuracy ($p=0.0366$) and weighted F1
($p=0.0463$).
These results provide statistical evidence that EXIST
outperforms the strongest baseline on EAV.

\begin{table*}[t]
\centering
\color{black}
 
\scriptsize
\setlength{\tabcolsep}{5pt}
\renewcommand{\arraystretch}{1.05}

\caption{Subject-level comparison between EXIST
and DGCNN on EAV.
$\Delta$ denotes the performance difference
(EXIST minus DGCNN).
$p$-values are obtained using two-sided paired t-tests
across 27 subject--split pairs.}
\label{tab:subject_dgcnn}

\begin{tabular*}{\textwidth}{@{\extracolsep{\fill}}c c c c c c c c}
\toprule
Split & Subject
& EXIST Acc. (\%)
& DGCNN Acc. (\%)
& $\Delta$ Acc. (pp)
& EXIST F1 (\%)
& DGCNN F1 (\%)
& $\Delta$ F1 (pp) \\
\midrule

1 & S07 & 43.00 & 34.25 & \textbf{+8.75}
& 38.03 & 34.08 & \textbf{+3.95} \\

1 & S08 & 40.75 & 38.00 & \textbf{+2.75}
& 35.54 & 32.87 & \textbf{+2.67} \\

1 & S10 & 38.25 & 36.75 & \textbf{+1.50}
& 29.54 & 29.13 & \textbf{+0.41} \\

1 & S13 & 36.25 & 33.75 & \textbf{+2.50}
& 27.11 & 24.51 & \textbf{+2.60} \\

1 & S20 & 62.75 & 68.00 & $-5.25$
& 59.02 & 64.95 & $-5.93$ \\

1 & S22 & 40.25 & 43.50 & $-3.25$
& 31.61 & 38.14 & $-6.53$ \\

1 & S24 & 55.75 & 52.00 & \textbf{+3.75}
& 53.31 & 51.55 & \textbf{+1.76} \\

1 & S28 & 59.25 & 53.00 & \textbf{+6.25}
& 55.92 & 50.03 & \textbf{+5.89} \\

1 & S29 & 25.50 & 25.25 & \textbf{+0.25}
& 15.50 & 14.55 & \textbf{+0.95} \\

\midrule

2 & S01 & 40.25 & 33.00 & \textbf{+7.25}
& 35.37 & 27.90 & \textbf{+7.47} \\

2 & S04 & 54.25 & 52.75 & \textbf{+1.50}
& 49.94 & 48.32 & \textbf{+1.62} \\

2 & S14 & 27.25 & 25.75 & \textbf{+1.50}
& 23.06 & 16.51 & \textbf{+6.55} \\

2 & S23 & 33.50 & 37.50 & $-4.00$
& 30.39 & 33.23 & $-2.84$ \\

2 & S24 & 60.25 & 53.75 & \textbf{+6.50}
& 59.42 & 51.41 & \textbf{+8.01} \\

2 & S30 & 28.25 & 25.00 & \textbf{+3.25}
& 21.89 & 19.24 & \textbf{+2.65} \\

2 & S32 & 44.50 & 40.50 & \textbf{+4.00}
& 38.01 & 31.78 & \textbf{+6.23} \\

2 & S35 & 33.00 & 31.25 & \textbf{+1.75}
& 32.95 & 28.96 & \textbf{+3.99} \\

2 & S37 & 30.25 & 32.75 & $-2.50$
& 27.25 & 24.84 & \textbf{+2.41} \\

\midrule

3 & S02 & 31.50 & 35.75 & $-4.25$
& 23.88 & 28.46 & $-4.58$ \\

3 & S12 & 33.00 & 30.25 & \textbf{+2.75}
& 28.68 & 24.71 & \textbf{+3.97} \\

3 & S14 & 32.50 & 31.50 & \textbf{+1.00}
& 23.42 & 26.23 & $-2.81$ \\

3 & S15 & 36.50 & 29.25 & \textbf{+7.25}
& 32.59 & 22.11 & \textbf{+10.48} \\

3 & S20 & 69.25 & 69.75 & $-0.50$
& 68.15 & 69.57 & $-1.42$ \\

3 & S23 & 37.00 & 37.00 & 0.00
& 26.88 & 29.27 & $-2.39$ \\

3 & S24 & 58.00 & 57.00 & \textbf{+1.00}
& 56.65 & 57.29 & $-0.64$ \\

3 & S31 & 32.25 & 26.50 & \textbf{+5.75}
& 25.02 & 20.00 & \textbf{+5.02} \\

3 & S39 & 37.00 & 41.75 & $-4.75$
& 33.34 & 35.35 & $-2.01$ \\

\midrule

\multicolumn{2}{c}{\textbf{Paired t-test}}
& -- & --
& \textbf{$p=0.0366$}
& -- & --
& \textbf{$p=0.0463$} \\

\bottomrule
\end{tabular*}
\end{table*}


\paragraph{Comparison with EEG-SCMM on PME4.}

Table~\ref{tab:subject_scmm} reports the subject-level
comparison between EXIST and EEG-SCMM on PME4.
Across six subject--split evaluations, EXIST outperforms
EEG-SCMM in all six cases for both accuracy and
weighted F1.
Two-sided paired t-tests show statistically significant
improvements in accuracy ($p=0.0029$) and weighted F1
($p=0.0343$).
These results provide further evidence that EXIST
outperforms the strongest baseline on PME4.

\begin{table*}[t]
\centering
\color{black}
 
\scriptsize
\setlength{\tabcolsep}{5pt}
\renewcommand{\arraystretch}{1.05}

\caption{Subject-level comparison between EXIST
and EEG-SCMM on PME4.
$\Delta$ denotes the performance difference
(EXIST minus EEG-SCMM).
$p$-values are obtained using two-sided paired t-tests
across six subject--split pairs.}
\label{tab:subject_scmm}

\begin{tabular*}{\textwidth}{@{\extracolsep{\fill}}c c c c c c c c}
\toprule
Split & Subject
& EXIST Acc. (\%)
& EEG-SCMM Acc. (\%)
& $\Delta$ Acc. (pp)
& EXIST F1 (\%)
& EEG-SCMM F1 (\%)
& $\Delta$ F1 (pp) \\
\midrule

1 & S05 & 34.18 & 31.82 & \textbf{+2.36}
& 34.06 & 29.53 & \textbf{+4.53} \\

1 & S07 & 28.50 & 27.75 & \textbf{+0.75}
& 22.27 & 22.01 & \textbf{+0.26} \\

\midrule

2 & S03 & 32.00 & 29.50 & \textbf{+2.50}
& 27.34 & 25.71 & \textbf{+1.63} \\

2 & S06 & 30.02 & 28.11 & \textbf{+1.91}
& 27.43 & 23.82 & \textbf{+3.61} \\

\midrule

3 & S02 & 31.00 & 29.75 & \textbf{+1.25}
& 27.54 & 25.75 & \textbf{+1.79} \\

3 & S11 & 30.50 & 27.25 & \textbf{+3.25}
& 21.92 & 21.55 & \textbf{+0.37} \\

\midrule

\multicolumn{2}{c}{\textbf{Paired t-test}}
& -- & --
& \textbf{$p=0.0029$}
& -- & --
& \textbf{$p=0.0343$} \\

\bottomrule
\end{tabular*}
\end{table*}

\endgroup

\end{document}

%% file: math_commands.tex
\usepackage{amsmath,amsfonts,bm}

\def\eqref#1{equation~\ref{#1}}

\def\1{\bm{1}}

\DeclareMathAlphabet{\mathsfit}{\encodingdefault}{\sfdefault}{m}{sl}
\SetMathAlphabet{\mathsfit}{bold}{\encodingdefault}{\sfdefault}{bx}{n}

